\documentclass{article}
\ifdefined\pdfminorversion\pdfminorversion=7\fi
\usepackage[T1]{fontenc}
\usepackage{microtype,graphicx,booktabs,tabularx,ragged2e,capt-of}
\usepackage{amsmath,amssymb,float}
\usepackage[hyperfootnotes=false,bookmarksnumbered=true]{hyperref}

\let\paperaddcontentsline\addcontentsline
\usepackage[accepted]{mlsys2025}
\let\addcontentsline\paperaddcontentsline
\makeatletter
\renewcommand{\Notice@String}{\textit{Preprint.}}
\newcommand{\mlsyscorrespondingauthor@text}{\textsuperscript{*}Xiaotian Yu}
\makeatother
\hypersetup{pdfsubject={Video generation. Shenzhen Intellifusion Technologies Co., Ltd., Shenzhen, China}}
\mlsystitlerunning{SLA-IF: Low-Precision Sparse-Linear Attention for Video Generation}
\newcommand{\authoremail}[1]{{\small\href{mailto:#1}{#1}}}

\newcolumntype{L}[1]{>{\RaggedRight\arraybackslash}p{#1}}
\newcolumntype{Y}{>{\RaggedRight\arraybackslash}X}
\newcommand{\thead}[1]{\textbf{#1}}
\newcommand{\tablefont}{\par\smallskip\small\setlength\tabcolsep{4pt}\renewcommand{\arraystretch}{1.16}}

\begin{document}
\twocolumn[
\mlsystitle{SLA-IF: Low-Precision Sparse-Linear Attention\texorpdfstring{\\}{ }for Video Generation}
\mlsyssetsymbol{corresponding}{*}
\begin{mlsysauthorlist}
\begin{tabular}{@{}ccccc@{}}
\mlsysauthor{Debo Shi}{if} &
\mlsysauthor{Hongyu Yang}{if} &
\mlsysauthor{Hailong Li}{if} &
\mlsysauthor{Xiaotian Yu}{if,corresponding} &
\mlsysauthor{Aijun Li}{if} \\
\authoremail{shi.debo@intellif.com} &
\authoremail{yang.hongyu@intellif.com} &
\authoremail{li.hailong@intellif.com} &
\authoremail{yu.xiaotian@intellif.com} &
\authoremail{li.aijun@intellif.com}
\end{tabular}
\end{mlsysauthorlist}
\mlsysaffiliation{if}{Shenzhen Intellifusion Technologies Co., Ltd., Shenzhen, China}
\mlsyskeywords{Sparse attention, low-precision computation, video generation, GPU kernels}

\vskip 0.12in

\begin{abstract}
In low-precision video generation, preparing sparse attention inputs and rearranging intermediate results can offset the gains from faster matrix multiplication. \mbox{SLA-IF} targets modern GPUs with native MXFP8 support. It reduces data movement by jointly optimizing Sparse-Linear Attention (SLA) and the surrounding linear layers. Its sparse kernel assigns two 64-row query slices to a single thread block, sharing selected keys, values, and quantization metadata across 128 queries while maintaining independent row states. Packing FP8 probabilities for the next matrix multiplication and skipping redundant rescaling together reduce sparse-kernel latency by 19.34\% with bitwise-identical outputs on the tested input. For \mbox{Wan2.1-T2V-14B} on a single GPU, the SLA-IF attention operator saves 3.312~s per video with INT8 linear layers and 3.294~s with MXFP8 linear layers and fused input preparation. With three sampling steps, SLA-IF generates an 81-frame 720P video in 7.78~s, down from 21.70~s for the TurboDiffusion INT8 baseline (2.79\ensuremath{\times} speedup). In a separate four-step evaluation, motion smoothness decreases by 0.036 points on a 100-point scale.

\end{abstract}
]
\printAffiliationsAndNotice{}

\section{Introduction}\label{sec:1}

Video diffusion models repeatedly apply attention to long sequences of video tokens. For an 81-frame video at $1280 \times 720$ resolution, each self-attention head in Wan2.1-T2V-14B processes 75,600 queries~\cite{wan2025wanopenadvancedlargescale}. TurboDiffusion~\cite{zhang2025turbodiffusionacceleratingvideodiffusion} reduces this cost with few-step sampling, low-precision matrix multiplication, and Sparse-Linear Attention (SLA)~\cite{zhang2025slasparsitydiffusiontransformers}. SLA restricts the attention computation to selected blocks of keys and values and adds a learned linear correction.

Sparsity reduces arithmetic but leaves the kernel responsible for fetching selected blocks, converting probabilities, and updating output accumulators. These costs depend on how the kernel partitions queries and how it passes intermediate results between operations. The same issue arises outside attention. A linear layer can use low-precision inputs only after the preceding operation has produced the required values, scales, and layout.

The SLA-IF attention operator exploits a difference in granularity between block selection and softmax updates. In this configuration, 128 queries share a single list of key blocks, but each query maintains its own softmax state and output accumulator. A cooperative thread array (CTA) can therefore reuse keys and values across query tiles while updating each row independently. The kernel packs probabilities and writes outputs in the layouts required by the operations that consume them.

SLA-IF combines this attention operator with MXFP8 Compute and Fusion, which applies MXFP8 to 400 linear layers and fuses selected operations that prepare their inputs. The evaluation measures how much generation time the attention operator saves before and after these optimizations accelerate the surrounding model.

This work makes three contributions.

\begin{itemize}
  \item \textbf{Sparse attention kernel design.} The SLA-IF kernel decouples query tiling from block selection. Two 64-row query tiles in the same CTA share the key and value blocks selected for a single 128-row query block. With this mapping fixed, enabling paired FP8 conversion and conditional output rescaling together reduces mean sparse-kernel latency by 19.34\%. All four variants in this ablation produce bitwise-identical outputs on the tested input.
  \item \textbf{Fusion in the SLA operator.} The linear branch computes and consumes query features on chip. A fused kernel adds the two branch outputs and transposes the result in a single pass. On captured first-layer inputs, the SLA-IF attention operator achieves a 2.53\ensuremath{\times} speedup over SLA with a shared fixed block list. The speedup is 2.54\ensuremath{\times} when each operator selects its own blocks and the measurement includes selection time.
  \item \textbf{End-to-end evaluation.} Across four TurboDiffusion configurations, optimizing attention saves nearly the same amount of time per video with INT8 linear layers (3.312~s) and with MXFP8 Compute and Fusion (3.294~s). For three-step generation, the full SLA-IF system achieves a 2.79\ensuremath{\times} speedup over the TurboDiffusion INT8 baseline.
\end{itemize}

\section{Related Work}\label{sec:2}

\subsection{Sparse and Quantized Attention}\label{sec:2.1}

SLA~\cite{zhang2025slasparsitydiffusiontransformers} combines block-sparse attention with learned linear compensation. SageAttention2~\cite{zhang2025sageattention2technicalreportaccurate} uses low-precision matrix multiplication and probability prescaling. SpargeAttention~\cite{pmlr-v267-zhang25ch} combines block selection with online sparse execution, and its public implementation uses paired FP8 conversion and 128-bit stores. SLA-IF retains SLA's trained parameters and maps these low-precision operations to the probability fragments and output channels produced by the Blackwell pipeline.

\subsection{Query Tiling and Warp Specialization}\label{sec:2.2}

FlashAttention-4 (FA4)~\cite{zadouri2026flashattention4algorithmkernelpipelining} uses warp specialization, tensor memory (TMEM), and conditional rescaling on Blackwell. Tessera~\citep[Section~4.2]{liu2026decouplinglogicalmasksgpu} decouples logical masks from execution tiles. Its H100 example assigns the two 64-row slices of a 128-row query block to separate CTAs. SLA-IF assigns both slices to one CTA so they can share K/V buffers and quantization metadata. Table~\ref{tab:D1} summarizes how SLA-IF adapts these techniques.

\subsection{Low-Precision Inference and Operator Fusion}\label{sec:2.3}

TurboDiffusion~\cite{zhang2025turbodiffusionacceleratingvideodiffusion} combines sparse attention, INT8 linear layers, and few-step sampling. Sol-H3~\cite{li2026solh3recursiveselfimprovementminimaxh3} jointly optimizes sparse attention, MXFP8 matrix multiplication, and input preparation for MiniMax-H3 inference. SparkDiffusion~\citep[Section~4.3]{liu2026sparkdiffusionmitigatinghighsparsitytrap} combines sparse attention training with fused FP8 inference for Wan video models. We study the interaction between a two-branch SLA implementation and model-side optimizations by independently varying the attention operator and the linear-layer configuration in a fixed Wan2.1 deployment.

\section{Background and Motivation}\label{sec:3}

\subsection{Sparse-Linear Attention}\label{sec:3.1}

SLA selects key blocks by pooled top-k scores and adds a learned linear compensation term to the sparse output~\cite{zhang2025slasparsitydiffusiontransformers}. Let $Q$, $K$, and $V$ be the inputs for one attention head of dimension $d$, and let $J(i)$ denote the set of key positions selected for the logical query block containing row $i$. The ideal sparse branch is

\begin{equation}\label{eq:1}
  S_{ij}=Q_iK_j^{\mathsf T}/\sqrt d,\quad
  O_{s,i}=\frac{\sum_{j\in J(i)}\exp(S_{ij})V_j}
  {\sum_{j\in J(i)}\exp(S_{ij})}.
\end{equation}

For the linear branch, the feature map $\phi$ is a softmax over the feature dimension. The branch computes

\begin{equation}\label{eq:2}
  \begin{gathered}
  A=\sum_j\phi(K_j)^{\mathsf T}V_j,\quad b=\sum_j\phi(K_j),\\
  L_i=\frac{\phi(Q_i)A}{\epsilon+\phi(Q_i)b^{\mathsf T}},
  \quad \epsilon=10^{-5}.
  \end{gathered}
\end{equation}

Full SLA combines the branches as

\begin{equation}\label{eq:3}
  Y_i=O_{s,i}+\Pi_l(L_i),
\end{equation}

where $\Pi_l$ is the trained linear projection, including its weights and bias. It provides a learned approximation to the residual left by sparse attention.

The sparse implementation computes query--key dot products (QK) with INT8 operands and INT32 accumulation. It restores scales and computes softmax in FP32, multiplies probabilities by values (PV) with FP8 operands and FP32 accumulation, and returns BF16. Equation~\eqref{eq:1} defines the mathematical reference. Measured error includes quantization, rounding, and the effect of the unmasked K tail described in Appendix~\ref{sec:A}. Query slicing changes the execution granularity within a CTA. Each slice inherits the block indices and scales of its logical query block.

\subsection{Data Movement in Blackwell Attention Kernels}\label{sec:3.2}

On Blackwell, the Tensor Memory Accelerator (TMA) transfers tensors asynchronously. Tensor memory (TMEM) holds matrix operands and intermediate state. Matrix multiply--accumulate (MMA) instructions issue Tensor Core operations. Specialized warps coordinate loading, matrix operations, softmax, and output correction through data readiness dependencies.

After the low-precision QK multiply, softmax accesses the scores, updates the normalization state, and produces probabilities. The probabilities must be packed into the TMEM layout consumed by PV. Output correction reads and updates existing accumulators, and writeback requires indexing, normalization, and BF16 rounding. These operations consume execution and storage resources alongside the MMA pipeline. On the model side, writing a high-precision normalization or activation result for a separate quantization kernel incurs an additional traversal of the intermediate tensor. Producing the downstream representation directly can remove that traversal.

\subsection{The Cost of Quantization and Layout Conversion}\label{sec:3.3}

The cost of quantization and layout conversion can change which implementation is fastest. On the same random input, the native FlashAttention-4 (FA4) N128 kernel~\cite{zadouri2026flashattention4algorithmkernelpipelining} runs in 7.149~ms, compared with 10.786~ms for the SLA-IF sparse kernel (Table~\ref{tab:4}). Including preparation increases the corresponding latencies to 19.802~ms and 12.733~ms. The two implementations differ in precision, selected blocks, and tail handling, and each uses its own preparation code. This reversal motivates measuring the kernel and its input pipeline separately and optimizing the interfaces between them.

\section{SLA-IF Architecture and Kernel Design}\label{sec:4}

\subsection{SLA-IF Architecture}\label{sec:4.1}

\begin{figure*}[!t]
  \centering
  \includegraphics[width=\linewidth]{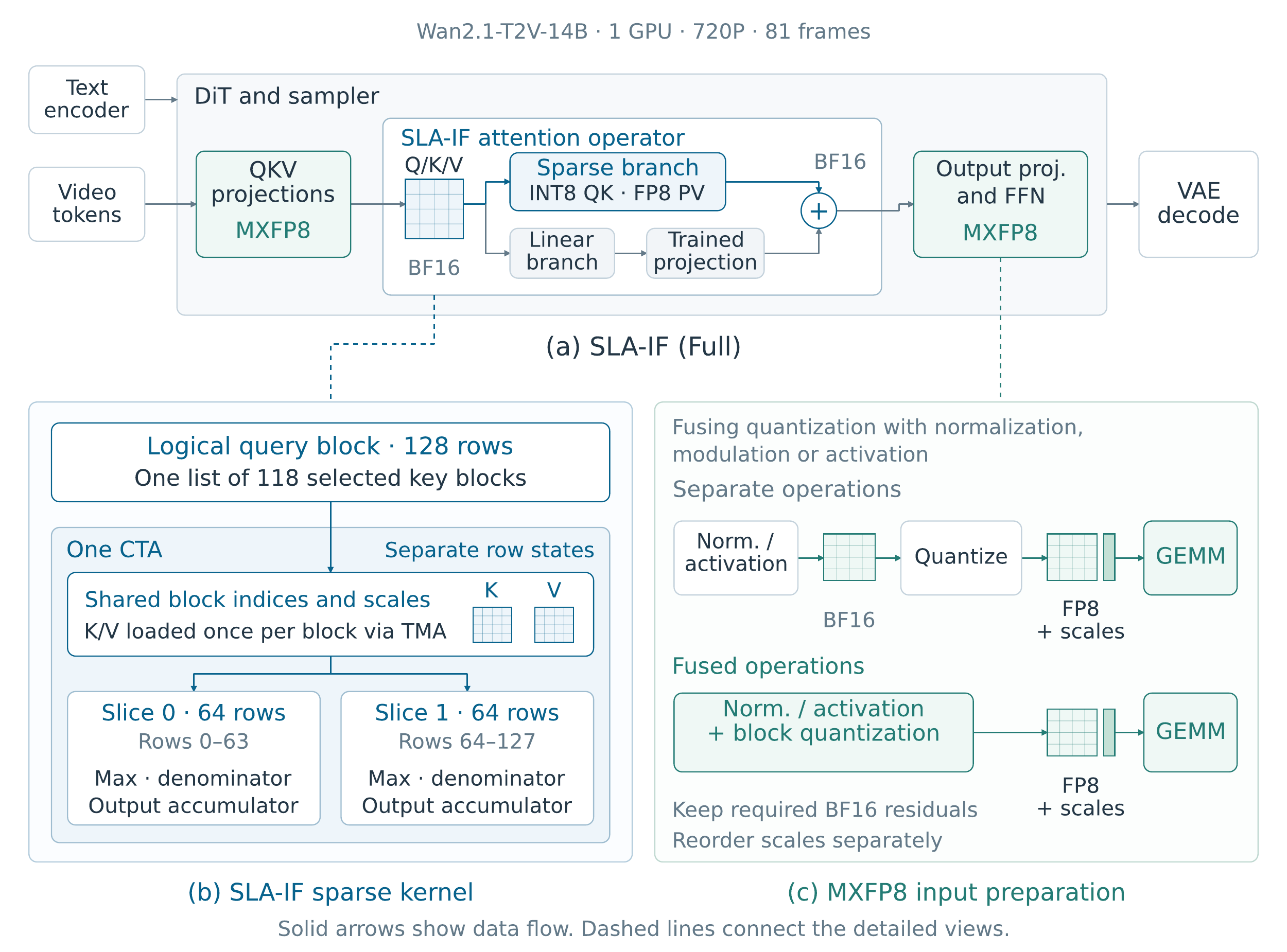}
  \caption{\textbf{System pipeline and interface design.} (a) In SLA-IF (Full), video tokens supply the self-attention Q, K, and V projections. Text conditions the DiT through cross-attention, which is omitted for clarity. The SLA-IF attention operator adds the sparse output to the projected linear output. (b) Within one CTA, the two 64-row slices of a 128-row query block share one block list, scales, and K/V buffers. Each slice maintains its own normalization and output states. (c) Fusing input preparation with quantization avoids materializing a BF16 intermediate where applicable. Required residuals and a separate scale rearrangement remain. Solid arrows show data flow. Dashed lines connect the detailed views.}
  \label{fig:1}
\end{figure*}

Figure~\ref{fig:1} shows how the SLA-IF attention operator processes a logical query block. The loading warp prepares each selected 64-token key/value block once for both query slices. The softmax warps pack probabilities for PV, while the correction warps update existing accumulators only when needed. We apply the same principle of producing the next operation's input directly in the model's quantized linear layers (\S\ref{sec:5}).

\subsection{Decoupling Block Selection from Query Tiling}\label{sec:4.2}

Queries in the same logical block access the same selected key blocks and share the quantization metadata. Their scores differ by row, so each row needs its own maximum, normalization denominator, and output accumulator.

A CTA processes rows 0--63 and 64--127 of the same logical query block as two slices. Splitting the work leaves both the 128-row selection granularity and the 64-token key blocks intact. The loading warp prepares a common block index list and K scales, then uses TMA to publish the selected K/V blocks into shared buffers. Each slice computes QK, softmax, and PV independently. Once the softmax warps have read a score tile, they reuse its TMEM storage for packed probabilities. The output accumulator occupies separate TMEM columns. Buffer readiness coordinates the loading and compute warps.

Sharing the buffers requires the producer to wait until both slices have finished consuming a block before reusing its slot. Appendix~\ref{sec:A} gives the warp assignments and buffer lifetimes.

\subsection{Online Softmax and Warp Synchronization}\label{sec:4.3}

For selected key block $t$, let $z_t$ denote the scores in the base-2 exponent domain. For each query row, we maintain its maximum $m_t$, denominator $l_t$, and output accumulator $O_t$. With probability prescaling constant $c=448$, the updates are

\begin{equation}\label{eq:4}
  \begin{gathered}
  m_t=\max(m_{t-1},\operatorname{rowmax}(z_t)),\\
  a_t=2^{m_{t-1}-m_t},\qquad p_t=c\,2^{z_t-m_t},
  \end{gathered}
\end{equation}

\begin{equation}\label{eq:5}
  \begin{gathered}
  l_t=a_tl_{t-1}+\operatorname{rowsum}(p_t),\\
  O_t=a_tO_{t-1}+\operatorname{FP8}(p_t)\widehat V_t.
  \end{gathered}
\end{equation}

The first block sets $m_1$ to its row maximum and $a_1=0$. It initializes $l_1$ from the FP32 row sum and $O_1$ from the first PV product. The denominator uses FP32 probabilities before conversion. The numerator uses FP8 probabilities and FP8 V in the MMA. After the last block, the kernel restores the per-channel V scale $d_V$ and rounds to BF16 as follows.

\begin{equation}\label{eq:6}
  Y_s=\operatorname{BF16}\!\left((O_T/l_T)\odot d_V\right).
\end{equation}

Here $Y_s$ denotes the BF16 approximation to the ideal sparse output $O_s$ in Eq.~\eqref{eq:1}. Equations~\eqref{eq:4}--\eqref{eq:6} describe the recurrence mathematically. The kernel implements the factor of 448 by subtracting $\log_2 448$ from $m_t$ before evaluating the base-2 exponential. It uses fast exponentiation and multiplies by an approximate reciprocal of $l_T$ at writeback. The softmax warps use $m_t$ to generate P and $a_t$ to rescale the previous denominator. They also publish $a_t$ to the correction warps. After the first block, PV waits for P, corrected O, and V. Skipping a unit rescale preserves this synchronization. Algorithm~\ref{alg:kernel} in Appendix~\ref{sec:A} gives the buffer lifecycle.

\begin{figure*}[!t]
  \centering
  \includegraphics[width=.94\linewidth]{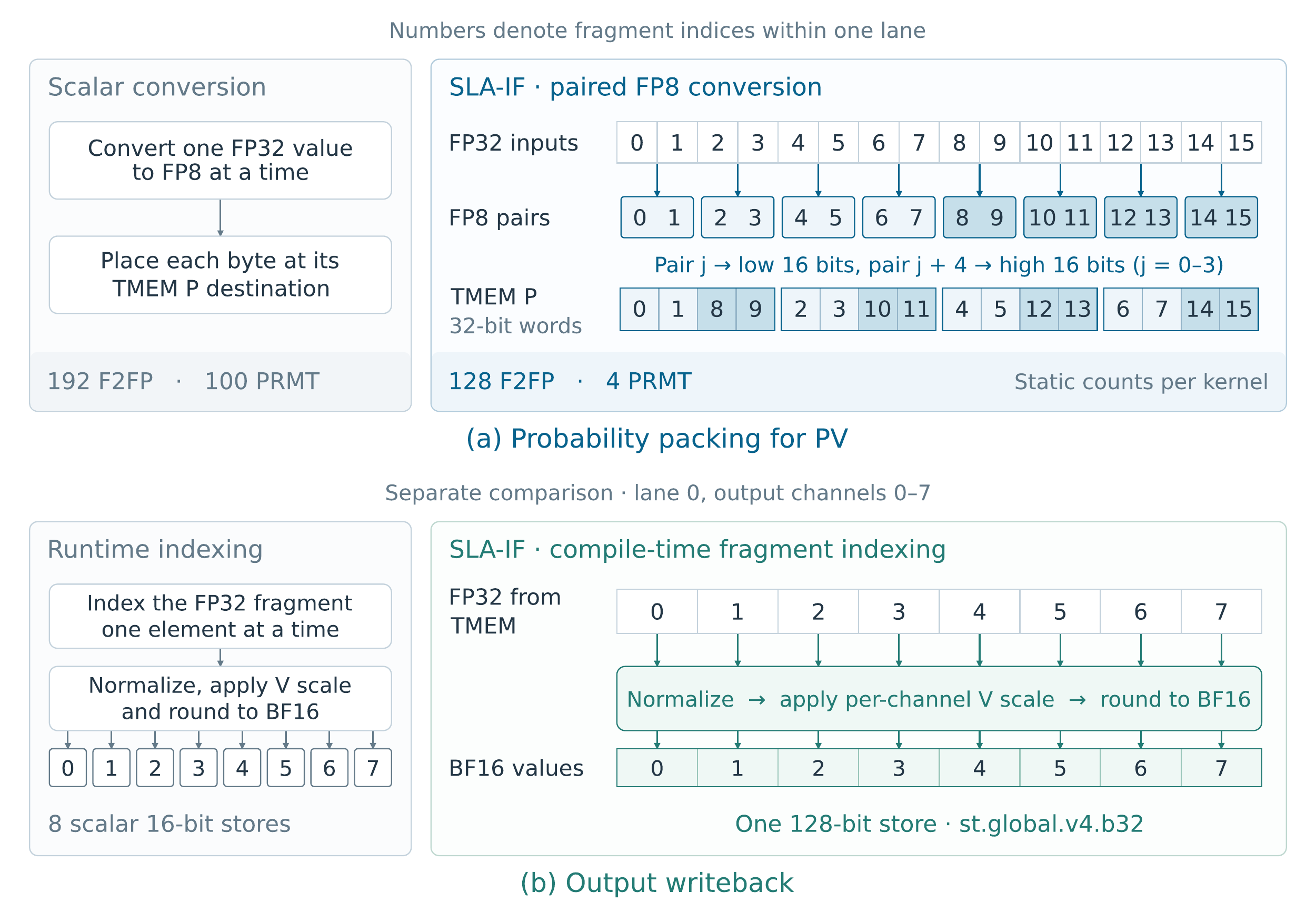}
  \caption{\textbf{Probability packing and output writeback in the SLA-IF sparse kernel.} (a) The first 32-bit word contains lane-local fragment elements 0, 1, 8, and 9 from low to high byte. Both variants skip unit rescaling. The scalar variant converts one probability at a time, whereas the paired variant converts two. F2FP and PRMT counts are static totals for each kernel (Table~\ref{tab:B9}). (b) A separate writeback comparison illustrates channels 0--7 in lane 0. Both paths normalize in FP32, restore the V scale, and round to BF16. With compile-time indexing, the kernel packs the eight rounded values into a single 128-bit store.}
  \label{fig:2}
\end{figure*}

\subsection{Conditional Rescaling and FP8 Probability Packing}\label{sec:4.4}

\textbf{Skipping redundant rescaling.} When a block leaves the row maximum unchanged, the factor $a_t$ in Eq.~\eqref{eq:4} equals one. The kernel uses $\tau=0$ and retains every positive update to the maximum. Following the conditional correction in FA4~\cite{zadouri2026flashattention4algorithmkernelpipelining}, a warp-wide vote determines whether any row needs rescaling. If all factors equal one, the warp skips the TMEM load, multiply, and store. It still signals completion so that later consumers can release the buffer.

\textbf{Paired FP8 conversion.} Converting each FP32 probability separately requires the softmax warp to rearrange individual bytes for the PV operand. We convert adjacent probabilities in pairs~\cite{zhang2025sageattention2technicalreportaccurate,pmlr-v267-zhang25ch} and assemble each 32-bit word directly in TMEM order. Figure~\ref{fig:2}(a) shows the first 16 elements of a lane's fragment. For $j=0,1,2,3$, pair $j$ occupies the low 16 bits of word $j$ and pair $j+4$ occupies the high 16 bits. The compiler resolves the pair indices. The denominator uses the original FP32 probabilities, and PV retains its FP8 format and scaling.

\subsection{Register Indexing and Vectorized Writeback}\label{sec:4.5}

The correction warps read FP32 output fragments from TMEM into registers. A loop with runtime indices accesses registers indirectly and incurs local-memory accesses in the compiled kernel. We expand the indices at compile time to expose which registers hold consecutive channels of the same query row.

The kernel normalizes in FP32, restores the per-channel V scale, and rounds each value to BF16 before packing eight adjacent channels into a 128-bit store (Figure~\ref{fig:2}(b)). This ordering preserves the rounding point and reduces the number of store requests for the same output byte count.

\subsection{Warp Specialization and Resource Allocation}\label{sec:4.6}

We implement the sparse kernel in CuTeDSL and use Triton for linear compensation and activation quantization~\cite{Tillet_2019,nvidia_cute_dsl}. Each CTA uses 512 threads, four K/V buffer slots, and 256 TMEM columns. Two groups of four warps compute softmax, one per slice. Four more warps correct and store the outputs of both slices. Table~\ref{tab:A1} summarizes the implementation, including the precision of intermediate tensors.

\section{System-Level Optimizations}\label{sec:5}

\subsection{Integration of Sparse and Linear Attention}\label{sec:5.1}

Full SLA includes block selection, Q/K quantization, V layout conversion and quantization, the sparse and linear branches, the trained projection, and the branch merge. The SLA-IF attention operator integrates the query-sliced kernel into this sequence and fuses parts of the linear feature computation and output layout conversion.

\begin{table*}[!t]
\centering
\caption{\textbf{TurboDiffusion baseline, SLA-IF component ablations, and full system.}}\label{tab:1}
\tablefont
\begin{tabularx}{\linewidth}{@{}L{.34\linewidth}Y L{.22\linewidth}@{}}
\toprule
\thead{Configuration} & \thead{Model compute} & \thead{SLA implementation} \\
\midrule
Baseline & TurboDiffusion INT8 & SLA \\
SLA-IF (Attention Only) & TurboDiffusion INT8 & SLA-IF attention operator \\
SLA-IF (MXFP8 Compute and Fusion Only) & MXFP8 linear layers with associated fusions & SLA \\
\textbf{SLA-IF (Full)} & \textbf{MXFP8 linear layers with associated fusions} & \textbf{SLA-IF attention operator} \\
\bottomrule
\end{tabularx}
\end{table*}

\textbf{Linear compensation.} Equation~\eqref{eq:2} requires a feature map for both K and Q. We compute the K features and their column sums in one pass and store the features for the matrix product that forms $A$. On the query side, a single kernel evaluates $\phi(Q)$ and immediately consumes it in the numerator and denominator. This removes a write and reread of the query feature tensor. The trained projection $\Pi_l$ runs separately.

\textbf{Branch merge.} The branch outputs use BHLD (batch, head, sequence length, head dimension), while the model consumes BLHD. Adding the branch outputs and then transposing to a contiguous BLHD tensor would require a second pass over the result. The fused add and transpose writes the sum directly to BLHD in BF16, ready for the model's output projection.

In generation runs, the SLA-IF attention operator selects blocks afresh at every layer and step. Block-list caching and cross-attention KV caching are disabled. The operator runs the sparse branch first and then the linear branch on the same CUDA stream. Full SLA timings capture the combined effect of these changes.

\subsection{MXFP8 Compute and Fusion}\label{sec:5.2}

MXFP8 Compute and Fusion covers 400 linear layers across 40 DiT blocks. Each block contributes four self-attention projections, four cross-attention projections, and two feed-forward projections. The other 47 linear modules, including 40 trained linear compensation projections, retain their original precision. The system configuration groups MXFP8 computation with producer fusion, quantized input sharing, and timestep conditioning reuse.

For these layers, each MXFP8 block contains 32 E4M3FN values along the reduction dimension of the matrix multiplication (GEMM) and one shared E8M0 scale~\cite{ocp_mx_2023}. PyTorch 2.8 calls cuBLAS through \texttt{torch.\_scaled\_mm}~\cite{pytorch_280,nvidia_cublas_129}, producing BF16 outputs. Input preparation matters because a standalone quantizer would reread the high-precision outputs of normalization, modulation, or activation kernels.

\textbf{Fused quantized input preparation.} At applicable sites, the kernel computes block scales and emits FP8 activations directly after layer normalization and modulation. In feed-forward layers, it computes the tanh approximation to GELU on chip and quantizes its outputs for the downstream projection. The fused residual path adds in FP32, rounds the sum to BF16 for storage, and converts that rounded value back to FP32 for normalization.

\textbf{Quantized input reuse in self-attention.} The Q, K, and V projections share one quantized activation tensor and its scales. Three separate GEMMs use their corresponding weights. In cross-attention, Q comes from the video activations, while K and V come from the text context.

The producer emits FP8 values and block scales. A separate kernel rearranges the scales for matrix multiplication. Full SLA still materializes a BF16 output before the next projection.

\textbf{Layout conversion and reuse.} SLA-IF fuses Q and K normalization with rotary position embeddings and transposition, so the attention operator accepts BHLD queries and keys alongside BLHD values. Within a process, requests reuse timestep tensors, their embeddings, and the corresponding modulation parameters. Our warm generation timings include this reuse.

\section{Evaluation}\label{sec:6}

We first measure how much generation time the attention optimization saves under each model configuration (\S\ref{sec:6.2}) and how SLA-IF affects video quality (\S\ref{sec:6.3}). We then separate input preparation from sparse execution and compare the full operators (\S\ref{sec:6.4}). Finally, we isolate the costs of probability conversion, output correction, and writeback (\S\ref{sec:6.5}).

\begin{table*}[!t]
\centering
\caption{\textbf{Generation time saved by enabling the SLA-IF attention operator.} Seconds saved are differences of unrounded latency estimates. Paired reductions use ratios of means within batches (Tables~\ref{tab:B1} and~\ref{tab:B2}). Intervals apply to the relative reductions.}\label{tab:2}
\tablefont
\begin{tabularx}{\linewidth}{@{}Yrrr@{}}
\toprule
\thead{Model configuration} & \thead{Time saved (s)} & \thead{Paired reduction (\%)} & \thead{95\% interval (\%)} \\
\midrule
TurboDiffusion INT8 & 3.312 & 15.27 & [15.25, 15.28] \\
MXFP8 Compute and Fusion & 3.294 & 29.80 & [29.74, 29.88] \\
\bottomrule
\end{tabularx}
\end{table*}

\begin{figure*}[!t]
  \centering
  \includegraphics[width=\linewidth]{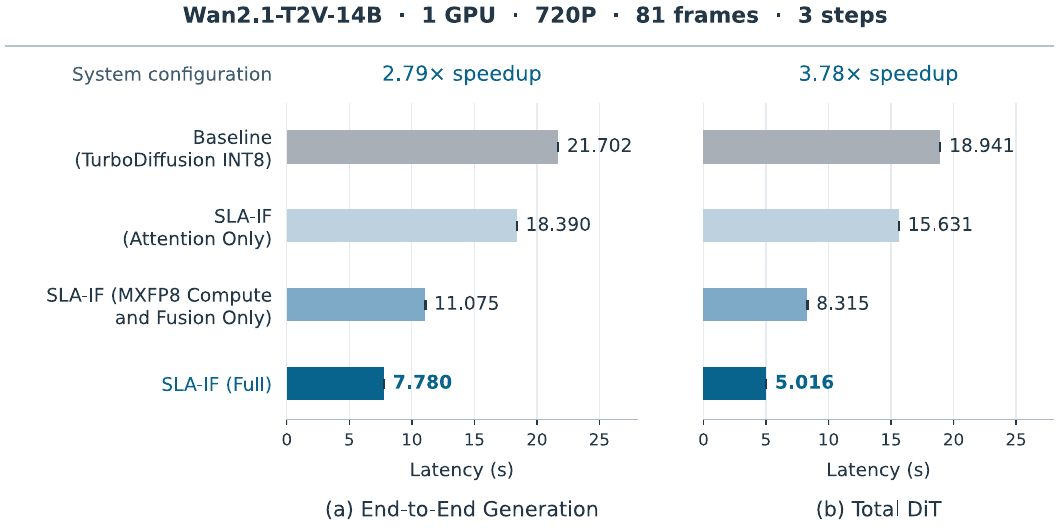}
  \caption{\textbf{Generation latency for SLA-IF and its component ablations.} Each run of Wan2.1-T2V-14B generates an 81-frame 720P video in three sampling steps. (a) Warm end-to-end latency includes text encoding, DiT and sampling, and VAE decoding. (b) Total DiT latency sums the three model calls. Both panels report seconds per video with 95\% paired-prompt bootstrap intervals. Speedups compare SLA-IF (Full) with the TurboDiffusion INT8 baseline (Table~\ref{tab:1}).}
  \label{fig:3}
\end{figure*}

\subsection{Experimental Setup}\label{sec:6.1}

\textbf{Workload and system configurations.} We generate 81-frame videos at $1280 \times 720$ with \mbox{Wan2.1-T2V-14B}.\footnote{Each experiment uses a single NVIDIA B200 GPU.} Table~\ref{tab:1} compares the TurboDiffusion INT8 baseline with SLA-IF and two component ablations. All four configurations generate complete videos. ``Only'' indicates which SLA-IF component is enabled. The attention component replaces the full SLA operator, including its linear branch and merge. Both configurations that enable it use the same INT8 QK and FP8 PV kernel. We use three sampling steps for performance and four for the separate quality evaluation, holding the schedule fixed within each comparison.

\textbf{Measurement methodology.} Each of two batches covers the same six prompts and two seeds (42 and 123) across all four configurations. We pair measurements on the same device. Warm generation time includes text encoding, all diffusion transformer (DiT) calls, sampler updates, variational autoencoder (VAE) decoding, and synchronization. It excludes model loading, compilation, warm-up, and video export. DiT time sums the synchronized model calls, including input and output casts.

\textbf{Operator benchmarks.} We use fixed random inputs for sparse-kernel measurements and captured first-layer activations for full SLA. The sparse workload has batch size 1, 40 heads, 75,600 positions, and head dimension 128. Each logical query block selects 118 of 1,182 key blocks, except for native FA4 N128 (\S\ref{sec:6.4}).

\textbf{Statistical methodology.} We report the mean of two batch medians for each latency. We bootstrap paired prompts for generation and paired rounds for operators, preserving repeated samples within each unit. Intervals cover the central 95\% of 20,000 bootstrap estimates. Appendix~\ref{sec:D} details the environment, warm-up, and sample counts.

\subsection{End-to-End Generation Latency}\label{sec:6.2}

Enabling the SLA-IF attention operator reduces warm generation latency from 21.702~s to 18.390~s with the baseline INT8 linear layers (Figure~\ref{fig:3}). With MXFP8 Compute and Fusion, the same replacement reduces latency from 11.075~s to 7.780~s. The two changes together yield a 2.789\ensuremath{\times} speedup over the baseline (95\% interval [2.786, 2.793]). Table~\ref{tab:2} compares the two reductions in seconds and as a fraction of the starting latency.

\begin{table*}[!t]
\centering
\caption{\textbf{Primary video quality comparison.} We subtract the baseline score from the score of the full SLA-IF system before rounding. VBench scores are on a 100-point scale, and VR is on its original scale.}\label{tab:3}
\tablefont
\begin{tabularx}{\linewidth}{@{}Yrrrr@{}}
\toprule
\thead{Metric} & \thead{Baseline} & \thead{SLA-IF (Full)} & \thead{Mean difference} & \thead{95\% bootstrap interval} \\
\midrule
Imaging quality (IQ) & 71.9395 & 71.9009 & \ensuremath{-}0.0386 & [\ensuremath{-}0.4612, +0.3862] \\
Overall consistency (OC) & 27.4413 & 27.3982 & \ensuremath{-}0.0431 & [\ensuremath{-}0.2684, +0.1577] \\
Aesthetic quality (AQ) & 60.6037 & 60.2637 & \ensuremath{-}0.3400 & [\ensuremath{-}0.9639, +0.2493] \\
Motion smoothness (MS) & 98.8708 & 98.8343 & \ensuremath{-}0.0364 & [\ensuremath{-}0.0650, \ensuremath{-}0.0055] \\
Subject consistency (SC) & 95.9031 & 95.7611 & \ensuremath{-}0.1420 & [\ensuremath{-}0.3598, +0.0865] \\
Video reward (VR) & 0.1363 & 0.1356 & \ensuremath{-}0.0007 & [\ensuremath{-}0.0057, +0.0047] \\
\bottomrule
\end{tabularx}
\end{table*}

\begin{figure*}[!t]
  \centering
  \includegraphics[width=\linewidth]{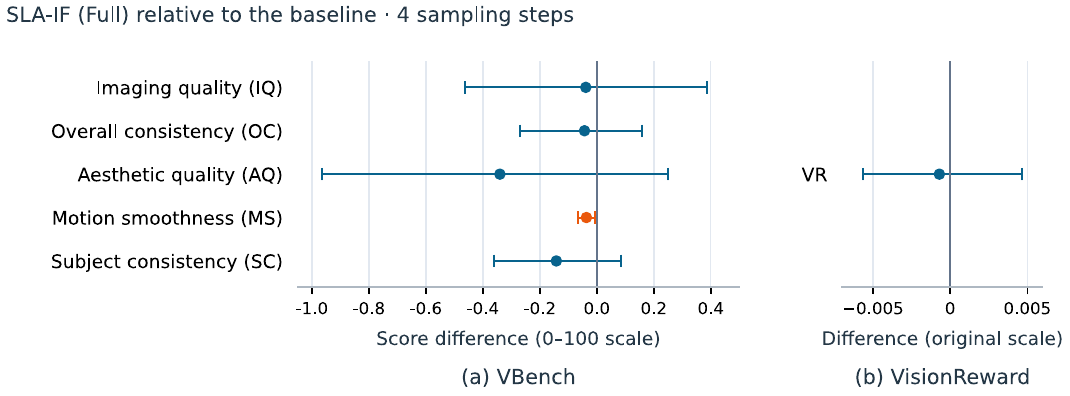}
  \caption{\textbf{Video quality differences relative to the baseline.} Points show the mean score for SLA-IF (Full) minus the baseline mean. Horizontal lines show 95\% prompt-cluster bootstrap intervals over 32 prompts with three seeds each. The dashed line marks zero. The left panel shows the five 100-point metrics, and the right panel shows VR on its original scale. The orange motion smoothness interval lies below zero. The other five intervals include zero.}
  \label{fig:4}
\end{figure*}

\textbf{Attention savings across model configurations.} The attention optimization saves 3.312~s with INT8 and 3.294~s with MXFP8 Compute and Fusion (Table~\ref{tab:2}). The second configuration retains 99.46\% of the absolute time savings observed in the first. The paired reduction rises from 15.27\% to 29.80\% because the same attention replacement saves nearly as many seconds from a shorter starting latency. In a second software environment, the corresponding savings are 3.3095~s and 3.2777~s (99.04\%, Table~\ref{tab:B3}).

\textbf{End-to-end latency breakdown.} The full SLA-IF system reduces total DiT time from 18.941~s to 5.016~s (3.78\ensuremath{\times}). VAE decoding still takes about 2.73~s, limiting the speedup of the complete pipeline. We summarize component and total times independently.

\subsection{Video Quality Evaluation}\label{sec:6.3}

The primary evaluation compares SLA-IF (Full) against the baseline on 32 predefined prompts, each with seeds 17, 29, and 53, for 192 videos. The five VBench~\cite{Huang_2024_CVPR} metrics are imaging quality (IQ), overall consistency (OC), aesthetic quality (AQ), motion smoothness (MS), and subject consistency (SC). OC measures alignment between the video and its text prompt. We also report the VisionReward~\cite{xu2026visionrewardfinegrainedmultidimensionalhuman} video reward score (VR). The VBench scores use a 100-point scale and VR retains its original scale. Higher values are better for each metric.

For each prompt, we first average the three paired seed differences and then bootstrap across prompts.

The full SLA-IF system scores lower on average on all six metrics (Tables~\ref{tab:3} and~\ref{tab:B4}). Aesthetic quality shows the largest mean decrease on the 100-point scale (0.340 points). Only the unadjusted interval for motion smoothness excludes zero (Figure~\ref{fig:4}), with an estimated decline of 0.036 points.

A post hoc comparison across four configurations found lower aesthetic quality when the SLA-IF attention operator was added to MXFP8 Compute and Fusion. Appendix~\ref{sec:B.3} reports the effect estimate, its interval, and the overlap with the primary sample.

\subsection{Attention Operator Latency and Numerical Error}\label{sec:6.4}

\textbf{Sparse attention kernels.} The four INT8 QK paths in Table~\ref{tab:4} use the same quantized inputs and ordered block lists. Sage FP16 denotes the precision of the per-block PV accumulation. FA4 uses FP8 QK. FA4 N64/M128 adapts the shared selection, whereas native FA4 N128 uses a separately precomputed list and different tail handling. All six timings exclude block selection.

\begin{table*}[!t]
\centering
\caption{\textbf{External operator latency and numerical error.} Latencies are CUDA event times in milliseconds. The second timing includes input preparation. Relative $L_2$ error is a percentage against the corresponding sparse reference.}\label{tab:4}
\tablefont
\setlength{\tabcolsep}{3pt}
\begin{tabularx}{\linewidth}{@{}L{.274\linewidth}Yrrr@{}}
\toprule
\thead{Implementation} & \thead{QK and block selection} & \thead{Sparse only} & \thead{With prep.} & \thead{Rel. $L_2$ (\%)} \\
\midrule
\textbf{SLA-IF sparse kernel} & \textbf{INT8 QK, fixed block list} & \textbf{10.786} & \textbf{12.733} & \textbf{3.9077} \\
Sage FP16 with PV threshold & INT8 QK, fixed block list & 31.202 & 33.857 & 3.9028 \\
Sparge FP32 with PV threshold & INT8 QK, fixed block list & 41.442 & 44.149 & 3.9027 \\
Sparge FP32 without PV threshold & INT8 QK, fixed block list & 31.937 & 34.658 & 3.9027 \\
FA4 adapted N64/M128 & FP8 QK, shared list with adapted encoding & 13.813 & 26.812 & 5.3320 \\
Native FA4 N128 & FP8 QK, separate precomputed list & 7.149 & 19.802 & 5.3334 \\
\bottomrule
\end{tabularx}
\end{table*}

Native FA4 N128 is fastest for the sparse kernel alone. Including quantization, layout conversion, and sparse metadata preparation moves the SLA-IF sparse kernel ahead of the other five implementations. The SLA-IF sparse kernel reads the block indices directly, while the other INT8 paths convert them to deltas and FA4 constructs its own metadata. This ordering depends on the adapters used here. Relative $L_2$ error compares each operator with FP32 sparse attention over the valid tokens of its own selected blocks (Appendix~\ref{sec:A}).

\textbf{Full SLA operator.} To test whether different block selections explain the speedup of full SLA, we give both implementations the same list selected by SLA. On captured first-layer inputs, latency drops from 42.443~ms to 16.771~ms (2.53\ensuremath{\times}). When each implementation selects its own blocks and we include selection time, latency drops from 44.383~ms to 17.470~ms (2.54\ensuremath{\times}). The gain therefore persists even when the selected blocks are identical. Both timing scopes include each implementation's K mean computation, input preparation, sparse and linear branches, trained projection, and merge.

\begin{table}[!t]
\centering
\caption{\textbf{Full SLA wall-clock latency on captured first-layer inputs, in milliseconds.} Table~\ref{tab:B6} reports 95\% intervals.}\label{tab:5}
\tablefont
\setlength{\tabcolsep}{3pt}
\begin{tabularx}{\linewidth}{@{}Yrr@{}}
\toprule
\thead{Timing scope} & \thead{SLA} & \thead{SLA-IF attention operator} \\
\midrule
Including block selection & 44.383 & 17.470 \\
Shared fixed block list & 42.443 & 16.771 \\
\bottomrule
\end{tabularx}
\end{table}

With block selection enabled, 8,631 of 23,640 block-index rows differ across implementations. The relative $L_2$ difference between their full outputs is approximately 0.803448\%, compared with 0.593952\% using the fixed shared list. K means and other numerical operations also differ. Across the two batches and both timing scopes, repeated calls to the SLA-IF attention operator on this input differed by $2.65\times10^{-7}$ to $3.68\times10^{-7}$ in relative $L_2$. Repeated calls to SLA on the same input produced bitwise-identical outputs.

\subsection{Sparse Kernel Ablation Study}\label{sec:6.5}

One controlled ablation varies probability packing and output correction. A separate writeback ablation varies output indexing and store width. Numerical checks, generated machine code, and dynamic store counts help explain the timing differences.

\textbf{Probability conversion and output rescaling.} We enable or disable redundant rescale skipping and paired FP8 conversion independently, giving four variants of the SLA-IF sparse kernel. All four variants use the same two-slice CTA, shared K/V loading, vectorized writeback, block order, quantized inputs, and synchronization dependencies. Disabling either mechanism restores an equivalent computation for the fixed input.

\begin{figure*}[!t]
  \centering
  \includegraphics[width=.90\linewidth]{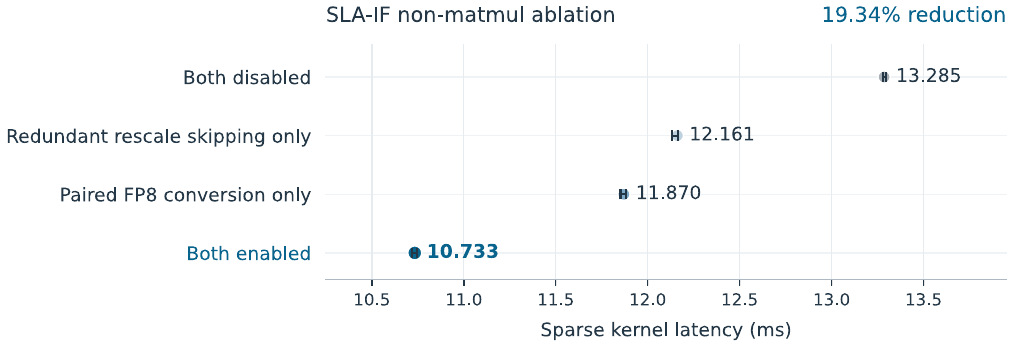}
  \caption{\textbf{Controlled ablation of two mechanisms in the SLA-IF sparse kernel.} Points show sparse-kernel latency, with thin error bars giving 95\% paired-round bootstrap intervals. The annotated reduction is based on paired round means. All four variants use vectorized writeback and preserve the required synchronization.}
  \label{fig:5}
\end{figure*}

Enabling both mechanisms reduces the mean latency across paired rounds by 19.34\% [19.24\%, 19.45\%] relative to disabling both. Each mechanism reduces latency on its own, and the version with both enabled is fastest. Appendix~\ref{sec:B} reports the conditional effects and interaction.

\begin{figure*}[!t]
  \centering
  \includegraphics[width=.93\linewidth]{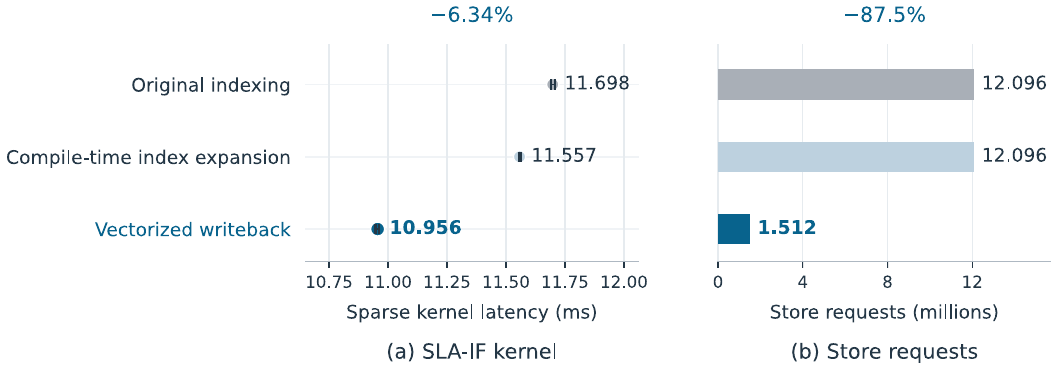}
  \caption{\textbf{Output indexing and writeback in the SLA-IF sparse kernel.} The left panel shows sparse-kernel latency for each writeback variant with 95\% paired-round bootstrap intervals. The right panel shows dynamic global store requests from profiling the corresponding implementations. The original indexing scheme uses a runtime loop. Annotations compare vectorized writeback with this scheme. Compile-time index expansion alone retains the original store width. Vectorized writeback adds 128-bit stores.}
  \label{fig:6}
\end{figure*}

In the compiled kernel, paired FP8 conversion reduces the static count of floating-point conversion instructions (F2FP) from 192 to 128 and byte permutations (PRMT) from 100 to 4. Redundant rescale skipping introduces a warp-wide vote and a branch that bypasses TMEM correction. All four variants have the same register count, stack frame, and TMEM allocation. The static disassembly shows zero local-memory loads and stores. Static counts describe code structure. The latency differences capture the net effects of changed instructions and scheduling.

All four variants agree bit for bit on all 387,072,000 BF16 output elements of the fixed input. This check compares kernel variants. Table~\ref{tab:4} reports error against the mathematical reference separately.

\textbf{Register indexing and vectorized writeback.} The writeback ablation compares runtime indexing, compile-time index expansion, and compile-time index expansion with vectorized stores. Together, compile-time indexing and vectorized stores reduce latency by 6.34\% [6.29\%, 6.44\%] relative to runtime indexing.

Compile-time index expansion removes the observed local-memory accesses and the 48-byte stack frame. Vectorized writeback reduces dynamic global store requests across the kernel from 12,096,000 to 1,512,000. DRAM writes remain approximately 0.75~GB, consistent with the unchanged output size. The 6.34\% reduction uses ratios of batch medians in the writeback study. The 19.34\% reduction uses paired round means in the two-mechanism study. The two reductions have different baselines and cannot be added. The external comparison (Table~\ref{tab:4}), mechanism ablation (Table~\ref{tab:B8}), and writeback ablation (Table~\ref{tab:B10}) come from separate timing runs.

\section{Discussion and Limitations}\label{sec:7}

\textbf{Attribution.} The full operator retains a 2.53\ensuremath{\times} speedup when both implementations use the same selected blocks. This comparison controls for selection but includes preparation, both branches, and their merge. The kernel ablations isolate two operations within a fixed two-slice CTA. They leave the effect of sharing K/V across slices unmeasured. The system ablations evaluate MXFP8 and fusion together.

\textbf{Scope.} The 99.46\% estimate is specific to the model, video dimensions, and GPU used in our experiments. This comparison does not establish a superadditive interaction. The timing intervals quantify variation across the sampled prompts or rounds in the tested software environments. Changes in sequence length, sparsity, and hardware may change the balance between computation and data movement.

\textbf{Numerics and quality.} Bitwise agreement in the kernel ablation does not extend to the full operator or to repeated generation runs. We evaluate quality on 32 predefined prompts using a different sampling schedule from the timing study. The intervals are unadjusted across metrics. The results establish neither statistical equivalence nor perceptual losslessness. Appendix~\ref{sec:C} shows selected frames. Appendix~\ref{sec:D} details the setup and measurement protocols.

\section{Conclusion}\label{sec:8}

The SLA-IF attention operator decouples the query block used for selection from the slices used for execution. Sharing the selected inputs within a CTA allows the kernel to retain SLA's block granularity while producing probabilities and outputs in the layouts required by the next operation. For Wan2.1-T2V-14B, optimizing attention saves about 3.3~s per video even after MXFP8 computation and fusion accelerate the surrounding model. SLA-IF generates an 81-frame video in 7.78~s, compared with 21.70~s for the TurboDiffusion INT8 baseline.

\clearpage
\phantomsection
\pdfbookmark[1]{References}{references}
\bibliographystyle{mlsys2025}
\bibliography{references}

\begin{thebibliography}{16}
\providecommand{\natexlab}[1]{#1}
\providecommand{\url}[1]{\texttt{#1}}
\expandafter\ifx\csname urlstyle\endcsname\relax
  \providecommand{\doi}[1]{doi: #1}\else
  \providecommand{\doi}{doi: \begingroup \urlstyle{rm}\Url}\fi

\bibitem[Darvish~Rouhani et~al.(2023)Darvish~Rouhani, Garegrat, Savell, More, Han, Zhao, Hall, Klar, Chung, Yu, Schulte, Wittig, Bratt, Stephens, Milanovic, Brothers, Dubey, Cornea, Heinecke, Rodriguez, Langhammer, Deng, Naumov, Micikevicius, Siu, and Verrilli]{ocp_mx_2023}
Darvish~Rouhani, B., Garegrat, N., Savell, T., More, A., Han, K.-N., Zhao, R., Hall, M., Klar, J., Chung, E., Yu, Y., Schulte, M., Wittig, R., Bratt, I., Stephens, N., Milanovic, J., Brothers, J., Dubey, P., Cornea, M., Heinecke, A., Rodriguez, A., Langhammer, M., Deng, S., Naumov, M., Micikevicius, P., Siu, M., and Verrilli, C.
\newblock \emph{{{\href{https://www.opencompute.org/documents/ocp-microscaling-formats-mx-v1-0-spec-final-pdf}{OCP Microscaling Formats (MX) Specification}}}}.
\newblock Open Compute Project, 2023.
\newblock Version 1.0.

\bibitem[Huang et~al.(2024)Huang, He, Yu, Zhang, Si, Jiang, Zhang, Wu, Jin, Chanpaisit, Wang, Chen, Wang, Lin, Qiao, and Liu]{Huang_2024_CVPR}
Huang, Z., He, Y., Yu, J., Zhang, F., Si, C., Jiang, Y., Zhang, Y., Wu, T., Jin, Q., Chanpaisit, N., Wang, Y., Chen, X., Wang, L., Lin, D., Qiao, Y., and Liu, Z.
\newblock {{\href{https://openaccess.thecvf.com/content/CVPR2024/html/Huang_VBench_Comprehensive_Benchmark_Suite_for_Video_Generative_Models_CVPR_2024_paper.html}{VBench: Comprehensive Benchmark Suite for Video Generative Models}}}.
\newblock In \emph{Proceedings of the IEEE/CVF Conference on Computer Vision and Pattern Recognition (CVPR)}, pp.\  21807--21818, June 2024.

\bibitem[Li et~al.(2026)Li, Yu, Chen, Li, Xue, Liu, Luo, Han, and Xie]{li2026solh3recursiveselfimprovementminimaxh3}
Li, Y., Yu, J., Chen, J., Li, H., Xue, S., Liu, H., Luo, P., Han, S., and Xie, E.
\newblock {Sol-H3: Recursive Self-Improvement for MiniMax-H3 Inference Acceleration on Sol-Engine across Cloud and Edge}.
\newblock \href{https://arxiv.org/abs/2609.35110v1}{arXiv:2609.35110v1}, 2026.

\bibitem[Liu et~al.(2026{\natexlab{a}})Liu, Yu, Li, and Jiang]{liu2026decouplinglogicalmasksgpu}
Liu, S., Yu, X., Li, W., and Jiang, W.
\newblock {Decoupling Logical Masks from GPU Execution for Dynamic Block-Sparse Attention}.
\newblock \href{https://arxiv.org/abs/2609.25869v1}{arXiv:2609.25869v1}, 2026{\natexlab{a}}.

\bibitem[Liu et~al.(2026{\natexlab{b}})Liu, Li, Zhang, Sun, Cai, Li, Xia, Liu, Ai, Wang, Wang, Qu, Zhang, Yuan, and Cui]{liu2026sparkdiffusionmitigatinghighsparsitytrap}
Liu, Y., Li, H., Zhang, Z., Sun, T., Cai, Y., Li, J., Xia, Y., Liu, T., Ai, B., Wang, A., Wang, J., Qu, L., Zhang, K., Yuan, K., and Cui, B.
\newblock {SparkDiffusion: Mitigating the High-Sparsity Trap --- A Unified Framework for up to $265\times$ Single-GPU Acceleration of Visual Generation}.
\newblock \href{https://arxiv.org/abs/2609.23153v1}{arXiv:2609.23153v1}, 2026{\natexlab{b}}.

\bibitem[{NVIDIA}(n.d.-a)]{nvidia_cublas_129}
{NVIDIA}.
\newblock \emph{{{\href{https://docs.nvidia.com/cuda/archive/12.9.0/cublas/index.html}{cuBLAS 12.9 Documentation}}}}.
\newblock NVIDIA, n.d.-a.
\newblock CUDA 12.9.

\bibitem[{NVIDIA}(n.d.-b)]{nvidia_cute_dsl}
{NVIDIA}.
\newblock \emph{{{\href{https://docs.nvidia.com/cutlass/latest/media/docs/pythonDSL/overview.html}{CuTe DSL Overview}}}}.
\newblock NVIDIA CUTLASS Documentation, n.d.-b.

\bibitem[{PyTorch Contributors}(2025)]{pytorch_280}
{PyTorch Contributors}.
\newblock \emph{{{\href{https://github.com/pytorch/pytorch/blob/v2.8.0/aten/src/ATen/native/cuda/Blas.cpp}{PyTorch v2.8.0: CUDA BLAS Implementation}}}}.
\newblock PyTorch, 2025.
\newblock Version 2.8.0.

\bibitem[Tillet et~al.(2019)Tillet, Kung, and Cox]{Tillet_2019}
Tillet, P., Kung, H.~T., and Cox, D.
\newblock {{\href{https://doi.org/10.1145/3315508.3329973}{Triton: an intermediate language and compiler for tiled neural network computations}}}.
\newblock In \emph{Proceedings of the 3rd ACM SIGPLAN International Workshop on Machine Learning and Programming Languages}, PLDI '19, pp.\  10--19. ACM, June 2019.
\newblock \doi{10.1145/3315508.3329973}.

\bibitem[Wan et~al.(2025)Wan, Wang, Ai, Wen, Mao, Xie, Chen, Yu, Zhao, Yang, Zeng, Wang, Zhang, Zhou, Wang, Chen, Zhu, Zhao, Yan, Huang, Feng, Zhang, Li, Wu, Chu, Feng, Zhang, Sun, Fang, Wang, Gui, Weng, Shen, Lin, Wang, Wang, Zhou, Wang, Shen, Yu, Shi, Huang, Xu, Kou, Lv, Li, Liu, Wang, Zhang, Huang, Li, Wu, Liu, Pan, Zheng, Hong, Shi, Feng, Jiang, Han, Wu, and Liu]{wan2025wanopenadvancedlargescale}
Wan, T., Wang, A., Ai, B., Wen, B., Mao, C., Xie, C.-W., Chen, D., Yu, F., Zhao, H., Yang, J., Zeng, J., Wang, J., Zhang, J., Zhou, J., Wang, J., Chen, J., Zhu, K., Zhao, K., Yan, K., Huang, L., Feng, M., Zhang, N., Li, P., Wu, P., Chu, R., Feng, R., Zhang, S., Sun, S., Fang, T., Wang, T., Gui, T., Weng, T., Shen, T., Lin, W., Wang, W., Wang, W., Zhou, W., Wang, W., Shen, W., Yu, W., Shi, X., Huang, X., Xu, X., Kou, Y., Lv, Y., Li, Y., Liu, Y., Wang, Y., Zhang, Y., Huang, Y., Li, Y., Wu, Y., Liu, Y., Pan,
  Y., Zheng, Y., Hong, Y., Shi, Y., Feng, Y., Jiang, Z., Han, Z., Wu, Z.-F., and Liu, Z.
\newblock {Wan: Open and Advanced Large-Scale Video Generative Models}.
\newblock \href{https://arxiv.org/abs/2503.20314}{arXiv:2503.20314}, 2025.

\bibitem[Xu et~al.(2024)Xu, Huang, Cheng, Yang, Xu, Wang, Duan, Yang, Jin, Li, Teng, Yang, Zheng, Liu, Ding, Zhang, Gu, Huang, Huang, Tang, and Dong]{xu2026visionrewardfinegrainedmultidimensionalhuman}
Xu, J., Huang, Y., Cheng, J., Yang, Y., Xu, J., Wang, Y., Duan, W., Yang, S., Jin, Q., Li, S., Teng, J., Yang, Z., Zheng, W., Liu, X., Ding, M., Zhang, X., Gu, X., Huang, S., Huang, M., Tang, J., and Dong, Y.
\newblock {VisionReward: Fine-Grained Multi-Dimensional Human Preference Learning for Image and Video Generation}.
\newblock \href{https://arxiv.org/abs/2412.21059v1}{arXiv:2412.21059v1}, 2024.

\bibitem[Zadouri et~al.(2026)Zadouri, Hoehnerbach, Shah, Liu, Thakkar, and Dao]{zadouri2026flashattention4algorithmkernelpipelining}
Zadouri, T., Hoehnerbach, M., Shah, J., Liu, T., Thakkar, V., and Dao, T.
\newblock {FlashAttention-4: Algorithm and Kernel Pipelining Co-Design for Asymmetric Hardware Scaling}.
\newblock \href{https://arxiv.org/abs/2603.05451v1}{arXiv:2603.05451v1}, 2026.

\bibitem[Zhang et~al.(2024)Zhang, Huang, Zhang, Wei, Zhu, and Chen]{zhang2025sageattention2technicalreportaccurate}
Zhang, J., Huang, H., Zhang, P., Wei, J., Zhu, J., and Chen, J.
\newblock {SageAttention2 Technical Report: Accurate 4 Bit Attention for Plug-and-play Inference Acceleration}.
\newblock \href{https://arxiv.org/abs/2411.10958v1}{arXiv:2411.10958v1}, 2024.

\bibitem[Zhang et~al.(2025{\natexlab{a}})Zhang, Wang, Jiang, Yang, Zheng, Xi, Wang, Zhu, Zhao, Stoica, Gonzalez, Zhu, and Chen]{zhang2025slasparsitydiffusiontransformers}
Zhang, J., Wang, H., Jiang, K., Yang, S., Zheng, K., Xi, H., Wang, Z., Zhu, H., Zhao, M., Stoica, I., Gonzalez, J.~E., Zhu, J., and Chen, J.
\newblock {SLA: Beyond Sparsity in Diffusion Transformers via Fine-Tunable Sparse-Linear Attention}.
\newblock \href{https://arxiv.org/abs/2509.24006v2}{arXiv:2509.24006v2}, 2025{\natexlab{a}}.

\bibitem[Zhang et~al.(2025{\natexlab{b}})Zhang, Xiang, Huang, Wei, Xi, Zhu, and Chen]{pmlr-v267-zhang25ch}
Zhang, J., Xiang, C., Huang, H., Wei, J., Xi, H., Zhu, J., and Chen, J.
\newblock {{\href{https://proceedings.mlr.press/v267/zhang25ch.html}{{S}parge{A}ttention: Accurate and Training-free Sparse Attention Accelerating Any Model Inference}}}.
\newblock In Singh, A., Fazel, M., Hsu, D., Lacoste-Julien, S., Berkenkamp, F., Maharaj, T., Wagstaff, K., and Zhu, J. (eds.), \emph{Proceedings of the 42nd International Conference on Machine Learning}, volume 267 of \emph{Proceedings of Machine Learning Research}, pp.\  76397--76413. PMLR, 13--19 Jul 2025{\natexlab{b}}.

\bibitem[Zhang et~al.(2025{\natexlab{c}})Zhang, Zheng, Jiang, Wang, Stoica, Gonzalez, Chen, and Zhu]{zhang2025turbodiffusionacceleratingvideodiffusion}
Zhang, J., Zheng, K., Jiang, K., Wang, H., Stoica, I., Gonzalez, J.~E., Chen, J., and Zhu, J.
\newblock {TurboDiffusion: Accelerating Video Diffusion Models by 100-200 Times}.
\newblock \href{https://arxiv.org/abs/2512.16093v1}{arXiv:2512.16093v1}, 2025{\natexlab{c}}.

\end{thebibliography}

\onecolumn
\appendix
\counterwithin*{table}{section}
\counterwithin*{figure}{section}
\counterwithin*{equation}{section}
\renewcommand{\thetable}{\thesection\arabic{table}}
\renewcommand{\thefigure}{\thesection\arabic{figure}}
\renewcommand{\theequation}{\thesection\arabic{equation}}
\renewcommand{\theHtable}{app.\thesection.\arabic{table}}
\renewcommand{\theHfigure}{app.\thesection.\arabic{figure}}
\renewcommand{\theHequation}{app.\thesection.\arabic{equation}}
\section{Implementation Details and Numerical Analysis}\label{sec:A}

\subsection{Implementation Overview}\label{sec:A.1}

\par\smallskip\noindent\begin{minipage}{\linewidth}
\centering
\captionof{table}{\textbf{Implementation choices and scope.}}\label{tab:A1}
\tablefont
\begin{tabularx}{\linewidth}{@{}L{.235\linewidth}Y@{}}
\toprule
\thead{Component} & \thead{Implementation} \\
\midrule
Sparse computation & INT8 QK with INT32 dot products, FP8 PV with FP32 accumulation, BF16 output. Probability prescaling of 448\ensuremath{\times}, $\tau=0$, unmasked K tail. \\
\addlinespace[3pt]
Block selection and query execution & Shared block indices and scales per logical query block. Two 64-row slices per CTA, with independent maxima, denominators, and output state. \\
\addlinespace[3pt]
On-chip resources & 512 threads. Two softmax groups, shared correction and writeback roles, MMA and loading roles. 256 TMEM columns, four K/V slots, and two score stages. \\
\addlinespace[3pt]
Full SLA interface & BLHD input and output by default. The model can pass pretransposed BHLD Q and K. Blocks reselected at every layer and step. K features materialized, Q features consumed on chip, trained projection executed separately. \\
\addlinespace[3pt]
MXFP8 coverage & 400 linear layers in the DiT blocks. The remaining 47 linear modules retain their original precision, including the trained compensation projections. \\
\addlinespace[3pt]
Elements and scale layout & E4M3FN elements and one E8M0 scale per 32 values. A separate operation rearranges the scales after fused production. \\
\addlinespace[3pt]
Dependencies & PyTorch 2.8.0 \texttt{torch.\_scaled\_mm} and cuBLAS for GEMM, Triton 3.4.0 for producer fusion, CuTeDSL 4.7.1 for sparse execution. \\
\addlinespace[3pt]
Retained computation and state & The three self-attention QKV GEMMs share one quantized input. Required BF16 residuals and full SLA outputs are retained. Block-list and cross-attention KV caching are disabled. \\
\bottomrule
\end{tabularx}
\end{minipage}\par\smallskip

\subsection{Input Layouts, Quantization, and Block Selection}\label{sec:A.2}

For the sparse-kernel and external-operator measurements, a CUDA generator with a fixed seed draws Q, K, and V sequentially from a standard normal distribution in BF16. V is then scaled by 0.25. The batch size is 1, with 40 heads, 75,600 query and key positions, and head dimension 128. The default block list selects 118 of 1,182 key blocks per logical query block. Native FA4 N128 uses the separate selection described in \S\ref{sec:B.4}. Full SLA measurements use captured first-layer activations.

The SLA-IF sparse kernel accepts INT8 Q and K in BHLD, a transposed, padded, and permuted FP8 V tensor, Q/K/V scales, the attention scale, absolute block indices, and a valid block count per logical query block. It returns BF16 in BHLD. Full SLA accepts BLHD inputs by default, also supports pretransposed BHLD Q and K, and returns BLHD. The four INT8 QK implementations use the same quantized inputs, scales, and ordered block lists.

Each logical query block contains 128 rows and executes as two 64-row slices. Key blocks contain 64 rows. The SLA-IF attention operator mean-pools Q and K by block and computes a global K mean from the pooled K vectors, weighting the final block by its valid length. It scores pooled queries against centered pooled keys and sorts the selected indices in ascending order. Both slices share this list and one Q scale. Each key block has its own K scale. V uses per-channel scales.

The kernel converts INT32 MMA scores to FP32 and applies Q/K scales and attention scaling. With quantization scales $d_Q$ and $d_K$, the score in Eq.~\eqref{eq:4} is

\begin{equation}\label{eq:A1}
  z_t=\left(\widehat Q\widehat K_t^{\mathsf T}\right)
  \frac{d_Qd_{K,t}}{\sqrt d\ln 2}.
\end{equation}

K centering adds a row-wise constant that cancels in ideal softmax. Probabilities use E4M3 FP8 and 448\ensuremath{\times} prescaling. With $\tau=0$, the kernel retains every positive maximum update. PV and the subsequent state accumulate in FP32. The denominator uses probabilities before conversion, and final writeback restores the V scales and rounds to BF16 as in Eq.~\eqref{eq:6}.

The sparse implementation leaves invalid positions in the K tail unmasked. The independent sparse reference uses valid tokens from each selected block, so the reported error includes the effect of this tail behavior. Native FA4 retains its own tail handling and block selection.

Equation~\eqref{eq:2} describes the linear branch in real arithmetic. The K-side Triton kernel computes the feature map in FP32 and atomically adds partial column sums to the FP32 vector $b$. It stores $\phi(K)$ in BF16 for the batched matrix multiplication that forms $A$. The Q-side kernel computes $\phi(Q)$ on chip, uses its FP32 values for the denominator, and supplies BF16 operands to the numerator dot product with FP32 accumulation. This avoids a write and reread of the full $\phi(Q)$ tensor. The trained projection $\Pi_l$ runs separately after $L$ is computed.

\subsection{Numerical Error and Bitwise Equivalence}\label{sec:A.3}

Relative $L_2$ error is

\begin{equation}\label{eq:A2}
  E_{\mathrm{L2}}=
  \sqrt{\frac{\sum_i\|O_i-R_i\|_2^2}{\sum_i\|R_i\|_2^2}},
\end{equation}

where $R$ is the corresponding independent reference. We convert BF16 bit patterns to FP32 and accumulate the error statistics on the CPU in FP64. Table~\ref{tab:4} multiplies this ratio by 100. The sparse reference covers the selected valid tokens, while the dense reference covers all valid tokens. Each error is normalized by its own reference norm.

On the fixed random input, the sparse relative $L_2$ error is 3.907654\% and the relative $L_2$ error against dense attention is 296.260516\%. The dense comparison also includes the approximation from block selection and depends on the dense reference norm. All four variants of the sparse kernel produce identical BF16 bit patterns on this input.

\subsection{Warp Roles and Buffer Management}\label{sec:A.4}

A CTA has 512 threads. Warps 0--3 and 4--7 compute softmax for the two query slices, respectively. Warps 8--11 handle output correction and final writeback for both slices, warp 12 issues MMA, and warp 14 loads shared data. The CTA allocates 256 TMEM columns, uses four K/V buffer slots, and stores scores in two stages. Each slice maintains its own row maximum, denominator, and O. Row scale, P, O, and K/V readiness and release follow their consumers' dependencies.

\begin{algorithm}[H]
\caption{Computation and dependencies in the SLA-IF sparse kernel.}\label{alg:kernel}
\small\setlength{\parskip}{1pt}
\makebox[1.65em][r]{\scriptsize 1}\quad \textbf{Input}\quad Quantized Q, K, V, scales, absolute block indices, and valid block count\par
\makebox[1.65em][r]{\scriptsize 2}\quad Initialize the shared K/V pipeline and independent state for two query slices\par
\makebox[1.65em][r]{\scriptsize 3}\quad Stage the selected indices and corresponding K scales in shared memory\par
\makebox[1.65em][r]{\scriptsize 4}\quad \textbf{For each} block in the valid prefix, in order\par
\makebox[1.65em][r]{\scriptsize 5}\quad \hspace*{1.4em}Wait for a shared K/V slot and load the selected K/V block\par
\makebox[1.65em][r]{\scriptsize 6}\quad \hspace*{1.4em}Issue QK for both slices when their operands and score buffers are ready\par
\makebox[1.65em][r]{\scriptsize 7}\quad \hspace*{1.4em}\textbf{For each} query slice, schedule the following operations as inputs become ready\par
\makebox[1.65em][r]{\scriptsize 8}\quad \hspace*{2.8em}Wait for QK scores and compute the row maximum and row scale\par
\makebox[1.65em][r]{\scriptsize 9}\quad \hspace*{2.8em}Publish the row scale and synchronize the paired softmax and correction warps\par
\makebox[1.65em][r]{\scriptsize 10}\quad \hspace*{2.8em}In the softmax warps, update the denominator using FP32 probabilities\par
\makebox[1.65em][r]{\scriptsize 11}\quad \hspace*{2.8em}Pack the probabilities in FP8 pairs and publish P\par
\makebox[1.65em][r]{\scriptsize 12}\quad \hspace*{2.8em}\textbf{If} this is the first block\par
\makebox[1.65em][r]{\scriptsize 13}\quad \hspace*{4.2em}Initialize O with the FP8 PV product when P and V are ready\par
\makebox[1.65em][r]{\scriptsize 14}\quad \hspace*{2.8em}\textbf{Otherwise}\par
\makebox[1.65em][r]{\scriptsize 15}\quad \hspace*{4.2em}Wait for the previous O and apply correction if any warp lane needs it\par
\makebox[1.65em][r]{\scriptsize 16}\quad \hspace*{4.2em}Signal readiness even when all factors are one\par
\makebox[1.65em][r]{\scriptsize 17}\quad \hspace*{4.2em}Wait for P, corrected O, and V, then accumulate the FP8 PV product\par
\makebox[1.65em][r]{\scriptsize 18}\quad \hspace*{1.4em}Release the shared slot after all relevant consumers finish\par
\makebox[1.65em][r]{\scriptsize 19}\quad Normalize, restore V scales, round to BF16, and write the output with vectorized stores\par
\end{algorithm}\smallskip

The pseudocode specifies the data dependencies and buffer lifecycle. Specialized warps execute the operations as the pipeline dependencies permit.

\clearpage
\section{Additional Experimental Results}\label{sec:B}

\subsection{Generation Latency and Paired Reductions}\label{sec:B.1}

\par\noindent\begin{minipage}{\linewidth}
\centering
\captionof{table}{\textbf{End-to-end generation and total DiT latency in the primary environment.} Estimates and 95\% intervals are in seconds.}\label{tab:B1}
\tablefont
\setlength{\tabcolsep}{3pt}
\begin{tabularx}{\linewidth}{@{}Yrrrr@{}}
\toprule
\thead{Configuration} & \thead{Generation} & \thead{95\% interval} & \thead{Total DiT} & \thead{95\% interval} \\
\midrule
Baseline & 21.702261 & [21.691013, 21.714127] & 18.941107 & [18.933245, 18.950141] \\
SLA-IF (Attention Only) & 18.390167 & [18.383187, 18.396570] & 15.630788 & [15.624417, 15.635309] \\
SLA-IF (MXFP8 Compute and Fusion Only) & 11.074609 & [11.069063, 11.093563] & 8.315429 & [8.309106, 8.329374] \\
\textbf{SLA-IF (Full)} & \textbf{7.780315} & \textbf{[7.767923, 7.786855]} & \textbf{5.015816} & \textbf{[5.004484, 5.023448]} \\
\bottomrule
\end{tabularx}
\end{minipage}\par

\par\noindent\begin{minipage}{\linewidth}
\centering
\captionof{table}{\textbf{Paired reductions in end-to-end generation latency with 95\% intervals.} Positive percentages indicate shorter latency.}\label{tab:B2}
\tablefont
\begin{tabularx}{\linewidth}{@{}Yrr@{}}
\toprule
\thead{Comparison} & \thead{Latency reduction (\%)} & \thead{95\% interval} \\
\midrule
Baseline $\rightarrow$ SLA-IF (Attention Only) & 15.265239 & [15.247573, 15.282889] \\
Baseline $\rightarrow$ SLA-IF (MXFP8 Compute and Fusion Only) & 48.944011 & [48.884512, 48.988820] \\
Baseline $\rightarrow$ SLA-IF (Full) & 64.161127 & [64.128750, 64.195435] \\
SLA-IF (MXFP8 Compute and Fusion Only) $\rightarrow$ SLA-IF (Full) & 29.804733 & [29.737460, 29.883303] \\
SLA-IF (Attention Only) $\rightarrow$ SLA-IF (Full) & 57.704639 & [57.666225, 57.750216] \\
\bottomrule
\end{tabularx}
\end{minipage}\par

Table~\ref{tab:2} uses two estimators. To obtain seconds saved, we subtract generation latency with the SLA-IF attention operator from generation latency with the baseline SLA operator within each model configuration, using unrounded estimates from the runs in Table~\ref{tab:B1}. Dividing the saving with MXFP8 Compute and Fusion by the saving with INT8 gives the fraction retained. We compute the same ratio separately in the second software environment (Table~\ref{tab:B3}).

For the relative reductions in Table~\ref{tab:B2}, we average the two seeds per prompt, compute the percentage reduction using the ratio of means over paired prompts in each batch, and average the two batch reductions. Both Tables~\ref{tab:B1} and~\ref{tab:B2} resample the original paired prompts.

\subsection{Performance Reproduction and Output Repeatability}\label{sec:B.2}

\par\noindent\begin{minipage}{\linewidth}
\centering
\captionof{table}{\textbf{End-to-end generation latency in the second software environment, in seconds.} Table~\ref{tab:1} defines the four configurations.}\label{tab:B3}
\tablefont
\begin{tabularx}{\linewidth}{@{}Y r@{}}
\toprule
\thead{Configuration} & \thead{End-to-end generation} \\
\midrule
Baseline & 21.727856 \\
SLA-IF (Attention Only) & 18.418367 \\
SLA-IF (MXFP8 Compute and Fusion Only) & 11.015903 \\
\textbf{SLA-IF (Full)} & \textbf{7.738190} \\
\bottomrule
\end{tabularx}
\end{minipage}\par

The speedup persists in the second software environment. In the primary environment, repeated runs of the baseline, SLA-IF (Attention Only), and SLA-IF (Full) each produced some outputs that differed at the bit level. We observed bitwise agreement across the tested repeats of SLA-IF (MXFP8 Compute and Fusion Only). Repeatability is limited to the evaluated inputs and environment.

\subsection{Video Quality Across System Configurations}\label{sec:B.3}

\par\noindent\begin{minipage}{\linewidth}
\centering
\captionof{table}{\textbf{Primary video quality results.} Each difference is the score for SLA-IF (Full) minus the baseline score. The five VBench scores are on a 100-point scale and VR is on its original scale.}\label{tab:B4}
\tablefont
\begin{tabularx}{\linewidth}{@{}Yrrrr@{}}
\toprule
\thead{Metric} & \thead{Baseline} & \thead{SLA-IF (Full)} & \thead{Mean difference} & \thead{95\% bootstrap interval} \\
\midrule
Imaging quality (IQ) & 71.939458 & 71.900874 & \ensuremath{-}0.038584 & [\ensuremath{-}0.461172, +0.386218] \\
Overall consistency (OC) & 27.441323 & 27.398203 & \ensuremath{-}0.043120 & [\ensuremath{-}0.268354, +0.157712] \\
Aesthetic quality (AQ) & 60.603738 & 60.263727 & \ensuremath{-}0.340011 & [\ensuremath{-}0.963931, +0.249263] \\
Motion smoothness (MS) & 98.870758 & 98.834308 & \ensuremath{-}0.036450 & [\ensuremath{-}0.064982, \ensuremath{-}0.005471] \\
Subject consistency (SC) & 95.903076 & 95.761120 & \ensuremath{-}0.141956 & [\ensuremath{-}0.359839, +0.086459] \\
Video reward (VR) & 0.136264 & 0.135567 & \ensuremath{-}0.000697 & [\ensuremath{-}0.005661, +0.004668] \\
\bottomrule
\end{tabularx}
\end{minipage}\par

The post hoc analysis compares all four configurations on the same 32 prompts and three seeds. Its 384 videos include all 192 videos from the primary comparison. Enabling the attention optimization when MXFP8 Compute and Fusion is already enabled changes aesthetic quality by \ensuremath{-}0.489280 points, with a 95\% interval of [\ensuremath{-}0.904308, \ensuremath{-}0.070339]. The intervals for the other simple effects and all six interaction terms include zero. These exploratory comparisons do not isolate the effects of individual optimizations within either component.

\par\noindent\begin{minipage}{\linewidth}
\centering
\captionof{table}{\textbf{Mean video quality scores in the exploratory four-configuration comparison.} The five VBench scores are on a 100-point scale and VR is on its original scale.}\label{tab:B5}
\tablefont
\setlength{\tabcolsep}{3pt}
\footnotesize
\begin{tabularx}{\linewidth}{@{}Yrrrr@{}}
\toprule
\thead{Metric} & \thead{Baseline} & \thead{SLA-IF (Attention Only)} & \thead{SLA-IF (MXFP8 Compute and Fusion Only)} & \thead{SLA-IF (Full)} \\
\midrule
IQ & 71.939458 & 72.025429 & 71.782605 & 71.900874 \\
OC & 27.441323 & 27.418820 & 27.563091 & 27.398203 \\
AQ & 60.603738 & 60.316138 & 60.753007 & 60.263727 \\
MS & 98.870758 & 98.862087 & 98.843316 & 98.834308 \\
SC & 95.903076 & 95.776495 & 95.852331 & 95.761120 \\
VR & 0.136264 & 0.136405 & 0.132466 & 0.135567 \\
\bottomrule
\end{tabularx}
\end{minipage}\par

For each metric, we estimate four simple effects by changing one component at each setting of the other. The interaction is the difference between the two effects of enabling the attention optimization, with and without MXFP8 Compute and Fusion. We use the same prompt clustering as in the primary evaluation. Intervals are unadjusted.

\subsection{Sparse Kernel and Full SLA Benchmarks}\label{sec:B.4}

\par\noindent\begin{minipage}{\linewidth}
\centering
\captionof{table}{\textbf{Full SLA wall-clock latency on captured first-layer inputs with 95\% intervals, in milliseconds.}}\label{tab:B6}
\tablefont
\setlength{\tabcolsep}{3pt}
\begin{tabularx}{\linewidth}{@{}Yrrrr@{}}
\toprule
\thead{Timing scope} & \thead{SLA} & \thead{95\% interval} & \thead{SLA-IF operator} & \thead{95\% interval} \\
\midrule
Full SLA including block selection & 44.382756 & [44.379217, 44.390424] & 17.470446 & [17.465215, 17.475977] \\
Full SLA with a shared fixed block list & 42.442806 & [42.438820, 42.452835] & 16.771273 & [16.768936, 16.775564] \\
\bottomrule
\end{tabularx}
\end{minipage}\par

Both timing scopes include input preparation, the sparse and linear branches, the trained projection, and the merge. Intervals resample four paired rounds per batch with five samples per round. \S\ref{sec:6.4} reports differences in selection and numerical results.

The Sage FP16 row in Table~\ref{tab:4} uses the baseline's PV path. It accumulates each block's FP8 PV product in FP16 and adds the result to the running output in FP32. This path and both FP32 variants call the same public SpargeAttn extension. All three consume the same INT8 Q/K and FP8 V payloads as the SLA-IF sparse kernel, with the same ordered block indices encoded as deltas. At a PV threshold of $10^6$, both thresholded variants process every selected block. FA4 uses FP8 QK. N64/M128 uses the shared selection, while native N128 selects 59 of 591 key blocks per 256-row logical query block and handles the partial tail separately.

For FA4, M and N denote the query and key tile dimensions. The preparation timings include quantization, layout conversion, and the metadata work each adapter performs. The INT8 QK paths reuse a precomputed K mean. The SLA-IF sparse kernel reads the absolute block list directly, while the other INT8 paths convert it to deltas inside the timed region. FA4 prepares FP8 tensors in BLHD and constructs its sparse metadata. Block selection, the linear branch, trained projection, and merge fall outside this timing scope. These measurements depend on the specific preparation adapters.

We compute numerical error against an independent FP32 attention reference using the original BF16 Q/K/V over valid tokens in each configuration's selected blocks, covering every valid query row. The reference excludes invalid tail positions, so the measured error includes the contribution of the tested kernel's tail behavior. Relative $L_2$ characterizes the sparse operator under this reference.

\par\noindent\begin{minipage}{\linewidth}
\centering
\captionof{table}{\textbf{External operator latency intervals, in milliseconds.} Table~\ref{tab:4} gives the point estimates. All intervals are 95\%.}\label{tab:B7}
\tablefont
\begin{tabularx}{\linewidth}{@{}Yrr@{}}
\toprule
\thead{Implementation} & \thead{Sparse kernel only} & \thead{Preparation + sparse kernel} \\
\midrule
SLA-IF sparse kernel & [10.778537, 10.793512] & [12.724719, 12.739207] \\
Sage FP16 with PV threshold & [31.198289, 31.204137] & [33.852882, 33.861156] \\
Sparge FP32 with PV threshold & [41.440128, 41.443297] & [44.147491, 44.151385] \\
Sparge FP32 without PV threshold & [31.933667, 31.937771] & [34.657455, 34.660488] \\
FA4 adapted N64/M128 & [13.809576, 13.817945] & [26.811022, 26.813045] \\
Native FA4 N128 & [7.141328, 7.155723] & [19.800706, 19.803500] \\
\bottomrule
\end{tabularx}
\end{minipage}\par

The bootstrap keeps all five samples in each of the 12 paired rounds resampled per batch.

\subsection{Kernel Ablations and Instruction Analysis}\label{sec:B.5}

\par\noindent\begin{minipage}{\linewidth}
\centering
\captionof{table}{\textbf{Controlled ablation of two mechanisms in the SLA-IF sparse kernel.} Latencies and 95\% paired-round bootstrap intervals are in milliseconds.}\label{tab:B8}
\tablefont
\begin{tabularx}{\linewidth}{@{}Yrr@{}}
\toprule
\thead{Variant} & \thead{Sparse-kernel latency} & \thead{95\% interval} \\
\midrule
Both disabled & 13.285375 & [13.277377, 13.293396] \\
Redundant rescale skipping only & 12.161123 & [12.131949, 12.165200] \\
Paired FP8 conversion only & 11.870402 & [11.851961, 11.882751] \\
Both enabled & 10.733054 & [10.718156, 10.743845] \\
\bottomrule
\end{tabularx}
\end{minipage}\par

Enabling both mechanisms reduces paired round-mean latency by 19.3381\% [19.2382\%, 19.4456\%]. Adding redundant rescale skipping with paired conversion already enabled reduces latency by 9.5877\% [9.4725\%, 9.7060\%]. Adding paired conversion with rescale skipping already enabled reduces latency by 11.7874\% [11.6597\%, 11.9212\%].

\par\noindent\begin{minipage}{\linewidth}
\centering
\captionof{table}{\textbf{Machine-code and resource evidence for the mechanism ablation.} Instruction counts are static totals for the entire kernel.}\label{tab:B9}
\tablefont
\begin{tabularx}{\linewidth}{@{}L{.26\linewidth}rrY@{}}
\toprule
\thead{Item} & \thead{Disabled} & \thead{Enabled} & \thead{Interpretation} \\
\midrule
F2FP, paired conversion & 192 & 128 & Fewer instructions for probability conversion \\
PRMT, paired conversion & 100 & 4 & Fewer probability permutation instructions \\
VOTE.ANY, rescale skipping & 0 & 2 & Warp-wide vote for conditional correction \\
MUFU, all four variants & 134 & 134 & Same static count \\
Registers, all four variants & 64 & 64 & Same compiler-reported register count \\
Stack size, all four variants & 0 bytes & 0 bytes & No LDL or STL in static disassembly \\
TMEM allocation, all four variants & 256 columns & 256 columns & Same on-chip allocation \\
\bottomrule
\end{tabularx}
\end{minipage}\par

Let 00 denote both mechanisms disabled, 01 paired FP8 conversion only, 10 redundant rescale skipping only, and 11 both mechanisms enabled. The interaction of round means, $D=T_{11}-T_{10}-T_{01}+T_{00}$, changes sign across batches (\ensuremath{-}0.075506 and +0.076964~ms). Its two-batch mean is +0.000729~ms.

The compiler reports 64 registers per thread and no stack allocation for all four variants. The kernel requests per-thread register limits of 184 for softmax warps, 80 for correction warps, and 64 for the other warps. Each CTA allocates 256 TMEM columns. Their static disassembly contains no LDL or STL instructions. The 48-byte stack frame and local-memory accesses occur in the runtime indexing variant of the separate writeback ablation in Table~\ref{tab:B10}.

\par\noindent\begin{minipage}{\linewidth}
\centering
\captionof{table}{\textbf{Independent writeback ablation in the SLA-IF sparse kernel.} Estimates and 95\% intervals are in milliseconds.}\label{tab:B10}
\tablefont
\begin{tabularx}{\linewidth}{@{}Yrr@{}}
\toprule
\thead{Implementation} & \thead{Sparse-kernel latency} & \thead{95\% interval} \\
\midrule
Original indexing (runtime) & 11.697810 & [11.691984, 11.706579] \\
Compile-time index expansion & 11.557339 & [11.554401, 11.563674] \\
Vectorized writeback & 10.955799 & [10.946680, 10.960528] \\
\bottomrule
\end{tabularx}
\end{minipage}\par

Vectorized writeback with compile-time index expansion reduces latency by 6.3432\% [6.2883\%, 6.4390\%] relative to runtime indexing. Figure~\ref{fig:6} reports the corresponding store requests and describes the output width.

\section{Qualitative Comparison of Generated Videos}\label{sec:C}

The first prompt in the primary evaluation serves as a fixed comparison. The other two prompts were selected after scoring because they had the largest mean decreases in motion smoothness. Figures~\ref{fig:C1}--\ref{fig:C3} compare the baseline with SLA-IF (Full) for all three seeds at frame indices 0, 16, 32, 48, 64, and 80, covering 18 videos and 108 frames.

\par\medskip\noindent\begin{minipage}{\linewidth}
  \centering
  \includegraphics[width=\linewidth]{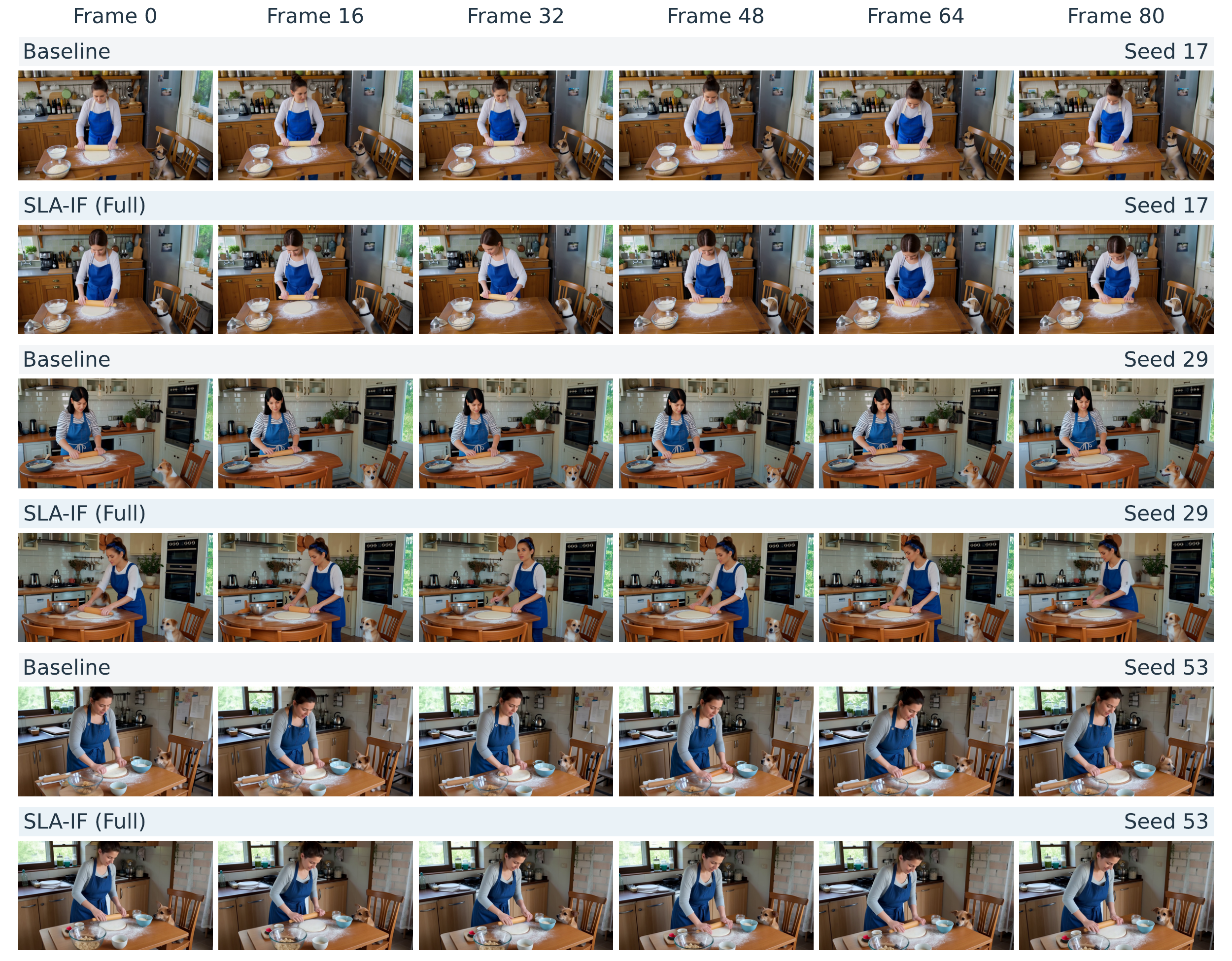}
  \captionof{figure}{\textbf{Rolling dough in a kitchen.} The prompt describes a person rolling dough and a small dog watching from beside a chair. For each seed, the figure pairs the baseline and the full SLA-IF system. Columns share frame indices, and the images are resized proportionally without cropping. Both systems retain the main subjects and theme, with differences in the person's pose and action timing.}
  \label{fig:C1}
\end{minipage}\par

\clearpage
\par\medskip\noindent\begin{minipage}{\linewidth}
  \centering
  \includegraphics[width=\linewidth]{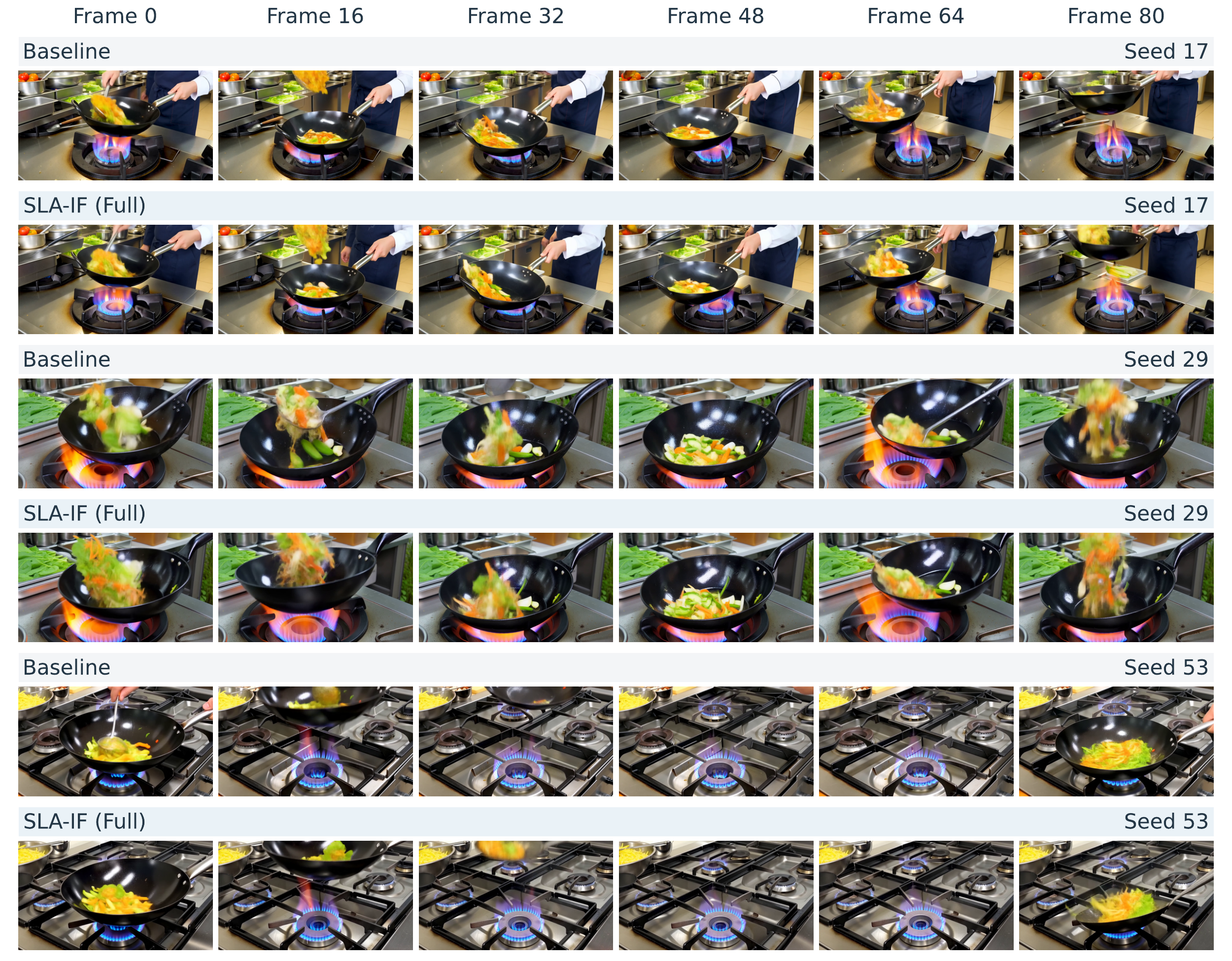}
  \captionof{figure}{\textbf{A chef tossing vegetables.} The configurations, seeds, and frame indices match Figure~\ref{fig:C1}. Both systems show motion blur, with differences in the phase of the toss and the outline of the airborne vegetables.}
  \label{fig:C2}
\end{minipage}\par

\clearpage
\par\medskip\noindent\begin{minipage}{\linewidth}
  \centering
  \includegraphics[width=\linewidth]{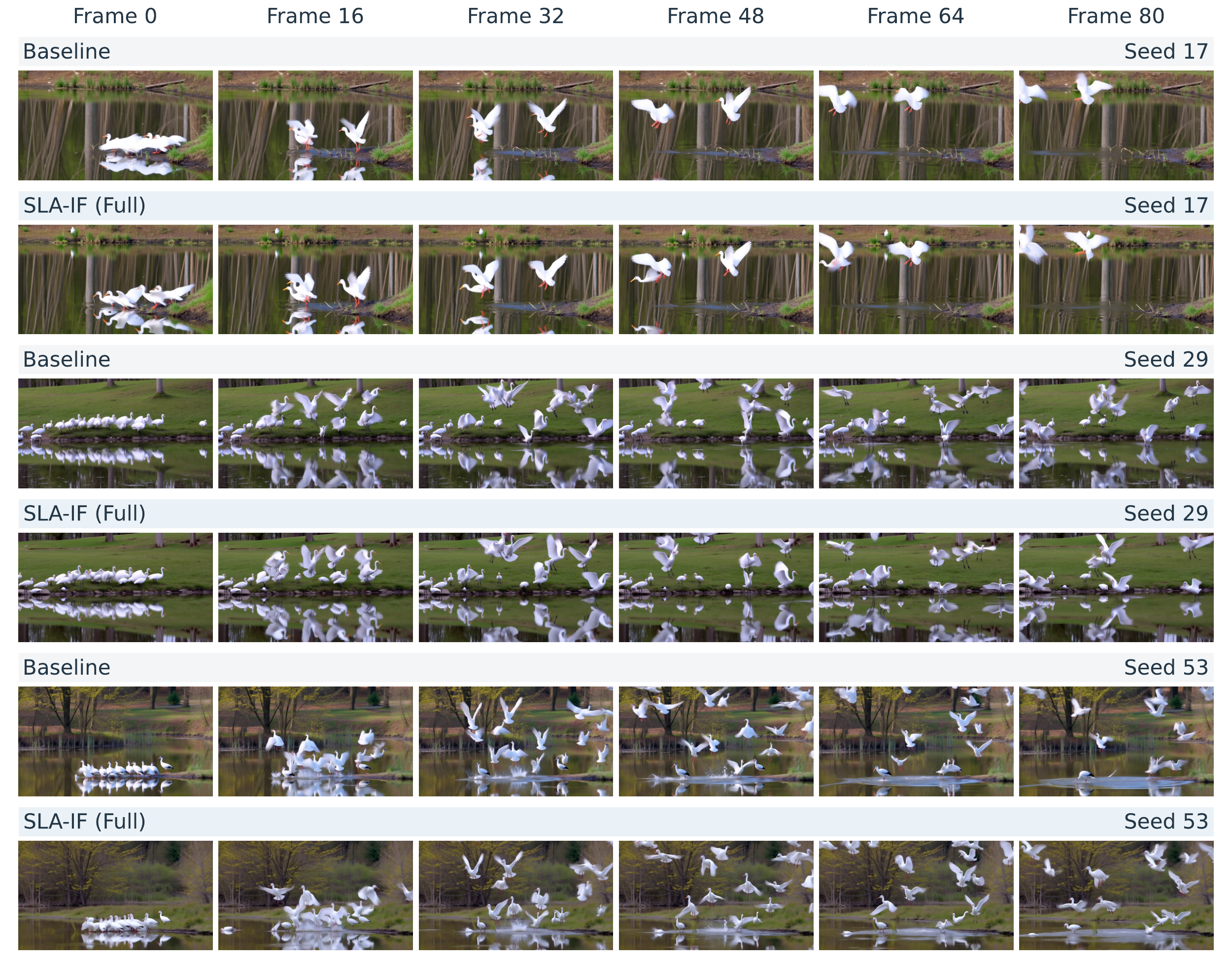}
  \captionof{figure}{\textbf{A flock of birds in flight.} The configurations, seeds, and frame indices match Figure~\ref{fig:C1}. In some frames, wings and outlines are difficult to distinguish where birds overlap.}
  \label{fig:C3}
\end{minipage}\par

These selected frames illustrate visual differences. They cannot establish temporal smoothness or estimate how often artifacts occur across the full set.

\clearpage
\section{Reproducibility and Code Availability}\label{sec:D}

\subsection{Implementation Choices and Prior Work}\label{sec:D.1}

The full operator and end-to-end benchmarks use the same SLA-IF sparse kernel. It combines paired FP8 conversion and conditional output rescaling with 128-bit output stores. This configuration corresponds to the variant with both mechanisms enabled in Table~\ref{tab:B8}.

Table~\ref{tab:D1} summarizes how SLA-IF adapts prior techniques to the sparse and linear branches of SLA and to the surrounding model.

\par\smallskip\noindent\begin{minipage}{\linewidth}
\centering
\captionof{table}{\textbf{Prior implementations and their adaptations in SLA-IF.}}\label{tab:D1}
\tablefont
\begin{tabularx}{\linewidth}{@{}L{.153\linewidth}L{.295\linewidth}Y L{.17\linewidth}@{}}
\toprule
\thead{Design} & \thead{Prior implementation} & \thead{SLA-IF adaptation} & \thead{See also} \\
\midrule
Query slicing and warp roles & Dual query processing and TMEM pipelining in FA4~\cite{zadouri2026flashattention4algorithmkernelpipelining}, separate CTAs in the H100 example of Tessera~\cite{liu2026decouplinglogicalmasksgpu} & Share block indices, scales, and K/V in one CTA with independent slice state & Figure~\ref{fig:1} and Appendix~\ref{sec:A} \\
\addlinespace[3pt]
Redundant rescale skipping & Conditional output correction in FA4~\cite{zadouri2026flashattention4algorithmkernelpipelining} & With $\tau=0$, skip unit rescaling and its TMEM correction while preserving synchronization & Figure~\ref{fig:5} and Table~\ref{tab:B8} \\
\addlinespace[3pt]
Paired FP8 conversion & Paired conversion in SageAttention and SpargeAttn~\cite{zhang2025sageattention2technicalreportaccurate,pmlr-v267-zhang25ch} & Pack probability pairs for the TMEM layout of P, reducing conversion and permutation instructions & Figures~\ref{fig:2} and~\ref{fig:5}, Table~\ref{tab:B9} \\
\addlinespace[3pt]
Vectorized writeback & 128-bit stores in SpargeAttn~\cite{pmlr-v267-zhang25ch} & Expand indices at compile time and pack eight values after BF16 rounding & Figures~\ref{fig:2} and~\ref{fig:6}, Table~\ref{tab:B10} \\
\addlinespace[3pt]
Full system integration & Low-precision deployments in TurboDiffusion~\cite{zhang2025turbodiffusionacceleratingvideodiffusion}, Sol-H3~\cite{li2026solh3recursiveselfimprovementminimaxh3}, and SparkDiffusion~\cite{liu2026sparkdiffusionmitigatinghighsparsitytrap} & Isolate the attention optimization with and without MXFP8 Compute and Fusion & Figures~\ref{fig:1}, \ref{fig:3}, and~\ref{fig:4}, Tables~\ref{tab:B1}--\ref{tab:B3} \\
\bottomrule
\end{tabularx}
\end{minipage}\par\smallskip

\subsection{Software Environment and Model Checkpoints}\label{sec:D.2}

The primary software environment runs Linux on x86\_64 with Python 3.11, CUDA 12.9, PyTorch 2.8.0+cu129, Triton 3.4.0, and CuTeDSL 4.7.1. The primary and second software environments use Quack 0.6.4 and 0.6.5, respectively. Table~\ref{tab:B3} reports generation latency in the second environment.

SLA-IF fuses Q and K normalization with rotary position embeddings (RoPE) and transposition. The attention operator receives Q and K in BHLD and V in BLHD. Within a process, warm-up and timed requests reuse one timestep tensor per sampling step, along with its time embedding and projected modulation parameters. The reported warm generation latencies include this reuse.

The model retains the trained linear compensation projections. The MXFP8 checkpoint reconstructed from public BF16 weights matched the benchmark checkpoint exactly across all 1,575 tensors, including 400 quantized weights, 400 scale tensors, and 775 unchanged tensors.

Video quality evaluation uses VBench and VisionReward-Video. The latter scores each video based on responses to 29 questions. On a subset of four videos, a second evaluation reproduced all 24 metric scores and 116 responses exactly.

\subsection{Measurement and Bootstrap Protocols}\label{sec:D.3}

\par\smallskip\noindent\begin{minipage}{\linewidth}
\centering
\captionof{table}{\textbf{Evaluation scope and sampling units.}}\label{tab:D2}
\tablefont
\begin{tabularx}{\linewidth}{@{}L{.17\linewidth}L{.38\linewidth}Y@{}}
\toprule
\thead{Evaluation} & \thead{Input and timing scope} & \thead{Samples and statistical units} \\
\midrule
Mechanism ablation & Fixed random input. Sparse kernel with prepared inputs. & Four variants, 480 samples in total, 20 calls per sample, and 50 warm-up calls per variant. \\
\addlinespace[3pt]
Output writeback ablation & Separate sparse-kernel comparison on the same fixed input. & Three variants, 360 timing samples in total. Separate measurement of dynamic global store requests. \\
\addlinespace[3pt]
External operators & Fixed random input. Sparse alone and preparation plus sparse computation measured separately. & Six configurations and two timing scopes, 1,440 samples in total, 20 calls per sample. \\
\addlinespace[3pt]
Full SLA & One captured first-layer activation. Separate timings with a shared fixed block list and with block selection included. & Two implementations and two timing scopes, 160 samples in total, five calls per sample. \\
\addlinespace[3pt]
End-to-end generation & Text encoding, all DiT and sampler work, and VAE decoding. Loading, warm-up, JIT compilation, and export outside the timed region. & Two batches \ensuremath{\times} four configurations \ensuremath{\times} six prompts \ensuremath{\times} two seeds, for 96 generation tasks. Generation and DiT latencies reported. \\
\addlinespace[3pt]
Primary video quality & Baseline and SLA-IF (Full) videos scored on six metrics. & 32 prompts \ensuremath{\times} three seeds \ensuremath{\times} two configurations, for 192 videos clustered by prompt. \\
\bottomrule
\end{tabularx}
\end{minipage}\par\smallskip

The kernel ablation and video generation experiments use separate GPUs of the same model. Each pair of measurements runs on the same device. We start with an idle GPU and leave clock and power settings unchanged. Generation timing follows one diagnostic request and one warm-up request without diagnostics. Diagnostic calls before and after each timed request are excluded from latency. The mechanism ablation, external-operator benchmarks, and full SLA benchmarks each use 50 warm-up calls per implementation and timing scope.

The primary generation and video quality experiments run without tensor parallelism. Peak memory allocated by PyTorch is 35.83, 35.80, 35.89, and 34.42~GiB for the four configurations in Table~\ref{tab:1}, respectively.

Each latency estimate is the arithmetic mean of two batch medians. Speedup is the ratio of the baseline estimate to the optimized estimate. Paired percentage reductions are computed within each batch and then averaged across batches. Generation uses ratios of means across paired prompts after averaging the two seeds within each prompt. The two-mechanism ablation uses ratios of mean times across paired rounds, and the writeback ablation uses ratios of medians.

Timing and quality intervals use 20,000 bootstrap replicates with fixed random seeds. The 2.5th and 97.5th percentiles of each bootstrap distribution give the 95\% interval. Each bootstrap sample yields a new estimate of the same statistic.

For generation latency, each replicate samples six paired prompts with replacement, keeping both batches, both seeds, and all configurations together for each selected prompt. For the mechanism, writeback, and external-operator comparisons, each replicate resamples 12 paired rounds within each batch. Full SLA uses four paired rounds per batch. Each sampled round retains all five samples. The timing intervals are conditional on the tested inputs and software environments.

For video quality, the three paired score differences for each prompt are averaged across seeds. The bootstrap then resamples the 32 prompts with replacement. The intervals are unadjusted for multiple comparisons.

\subsection{Code Availability}\label{sec:D.4}

The authors plan to make the SLA-IF implementation publicly available.

\end{document}